\pdfoutput=1
\documentclass[12pt,a4paper]{article}

\usepackage[utf8]{inputenc}
\usepackage[T1]{fontenc}

\usepackage[margin=1in]{geometry}

\usepackage{amsmath, amssymb, amsfonts, amsthm, mathtools}
\usepackage{bm}

\usepackage{graphicx}
\usepackage{float}
\usepackage{subcaption}
\usepackage{tikz}
\usetikzlibrary{arrows.meta, positioning, calc}

\usepackage{booktabs}
\usepackage{multirow}

\usepackage{algorithm}
\usepackage{algpseudocode}
\makeatletter
\AtBeginDocument{\providecommand{\theHALG@line}{\thealgorithm.\arabic{ALG@line}}%
  \renewcommand{\theHALG@line}{\thealgorithm.\arabic{ALG@line}}}
\makeatother

\usepackage[authoryear,round]{natbib}

\usepackage{xcolor}
\usepackage{titlesec}
\definecolor{secblue}{RGB}{20, 50, 130}        %
\definecolor{subsecblue}{RGB}{50, 110, 180}    %
\definecolor{citegreen}{RGB}{25, 110, 50}      %
\titleformat*{\section}{\Large\bfseries\color{secblue}}
\titleformat*{\subsection}{\large\bfseries\color{subsecblue}}
\titleformat*{\subsubsection}{\normalsize\bfseries\color{subsecblue}}

\usepackage{setspace}
\usepackage{hyperref}
\hypersetup{colorlinks=true, linkcolor=blue!70!black, citecolor=citegreen, urlcolor=blue!70!black,
  pdftitle={Nonlinear and State-Dependent Impulse Responses in Structural VARs: A Neural Network Approach},
  pdfauthor={Carlos Montes-Gald\'on}}
\usepackage{cleveref}

\usepackage{enumitem}
\theoremstyle{definition}

\newtheorem{assumption}{Assumption}   %
\crefname{assumption}{Assumption}{Assumptions}
\theoremstyle{plain}
\newtheorem{proposition}{Proposition}[section]

\newcommand{\R}{\mathbb{R}}
\newcommand{\E}{\mathbb{E}}
\newcommand{\Var}{\mathrm{Var}}

\newcommand{\diag}{\mathrm{diag}}

\newcommand{\N}{\mathcal{N}}
\newcommand{\LL}{\mathcal{L}}

\newcommand{\bfa}{\mathbf{a}}
\newcommand{\bfA}{\mathbf{A}}
\newcommand{\bfy}{\mathbf{y}}
\newcommand{\bfz}{\mathbf{z}}
\newcommand{\bfc}{\mathbf{c}}
\newcommand{\bfx}{\mathbf{x}}
\newcommand{\bfW}{\mathbf{W}}
\newcommand{\bfI}{\mathbf{I}}
\newcommand{\bfG}{\mathbf{G}}

\newcommand{\bfQ}{\mathbf{Q}}
\newcommand{\bfD}{\mathbf{D}}
\newcommand{\bfSigma}{\boldsymbol{\Sigma}}

\newcommand{\bfeta}{\boldsymbol{\eta}}

\newcommand{\bfmu}{\boldsymbol{\mu}}

\newcommand{\bfvarepsilon}{\boldsymbol{\varepsilon}}
\newcommand{\bfe}{\mathbf{e}}

\begin{document}

\title{\textbf{Nonlinear and State-Dependent \\ Impulse Responses in Structural VARs: \\ A Neural Network Approach}}

\author{
  Carlos~\textsc{Montes-Gald\'on}\\[4pt]
  \textit{European Central Bank}\\
  \textit{Directorate General Economics}\\[6pt]
  \texttt{Carlos.Montes-Galdon@ecb.europa.eu}
  \thanks{The views in this paper are my own and do not necessarily represent those of the European Central Bank or the Eurosystem. All errors are my own. I am grateful to Marek Jaroci\'nski, Elmar Mertens, Gerhard R\"unstler, Roberto De Santis, Oreste Tristani and members of the Working Group on Econometric Modelling of the Eurosystem for very useful comments. }
}

\date{December 2026}

\maketitle
\thispagestyle{empty}

\newpage

\begin{abstract}
\noindent
Linear structural VARs assume that the effects of a shock are proportional to its size and the same in every state of the economy, and most nonlinear alternatives specify the form of the nonlinearity in advance. We propose a Structural Monotonic Flow, a structural VAR in which neural networks learn this form and sign restrictions are the source of economic identification. Each variable is an increasing, state-dependent function of one linear combination of the shocks, so the sign restrictions hold for any shock size and in every state. In simulated economies, the method recovers the impulse responses well. In a panel of nine advanced economies, the responses show nonlinearities in the size and sign of the shocks and depend on the state. For example, after a year of high inflation, as in mid-2022, inflation responds on impact more than three times as strongly as in average conditions.


\end{abstract}

\newpage

\section{Introduction}\label{sec:intro}

Recovering structural shocks from macroeconomic time series, and measuring how they are transmitted to the economy, are central tasks of empirical macroeconomics and essential inputs to economic policy. In fact, decomposing economic fluctuations into their underlying drivers, and tracing how each driver propagates, allow central banks and fiscal authorities to diagnose the sources of downturns, calibrate their response and evaluate past decisions. Since \citet{sims1980} and \citet{blanchard1989}, structural vector autoregressions (SVARs) have been the workhorse framework for this purpose, with identifying restrictions motivated by economic theory decomposing the reduced-form innovations into economically meaningful shocks, such as demand, supply and monetary policy shocks. Much of the recent literature identifies these shocks with sign restrictions on the impact matrix of the SVAR, sometimes complemented by narrative or magnitude restrictions.

The standard SVAR rests, however, on a strong assumption: the mapping from the structural shocks to the observables is \textit{linear}. The effect of a shock is then proportional to its size, and it is the same whether the economy is in a recession or a boom and whether financial conditions are tight or loose. The assumption is convenient, because it gives impulse response functions (IRFs) in closed form that depend neither on the state nor on the size of the shock, but it is at odds with the models that economists use to study the transmission of shocks as well as with some other empirical evidence.

DSGE models, for example, predict rich nonlinear dynamics when they are solved beyond a first-order approximation or with global methods. For instance, the zero lower bound on nominal interest rates is an occasionally binding constraint that alters the transmission of monetary policy \citep{eggertsson2003}, with large effects on macroeconomic stabilization and on the effectiveness of unconventional policy instruments \citep{coenenmontesschmidt2021, coenenmontessmets2023}. Second-order perturbation solutions add squares and cross-products of the state variables and a constant correction for risk \citep{schmittgrohe2004}, so that the responses depend on the state and differ between positive and negative shocks, and third-order pruned solutions also let risk premia vary over time \citep{andreasen2018}. Models with financial frictions, solved with global methods, generate amplification whose strength depends on the state of the financial sector, and responses that differ between positive and negative shocks \citep{mendoza2010, brunnermeier2014}. In a small open economy with downward nominal wage rigidity and a currency peg, contractionary shocks cause involuntary unemployment while expansionary shocks raise wages \citep{schmittgrohe2016}, and \citet{hardinglindetrabandt2022, hardinglindetrabandt2023} show that a nonlinear Phillips curve arising from quasi-kinked demand can account for both the ``missing deflation'' of the Great Recession and the post-COVID inflation surge. These nonlinearities are central predictions of the models used in policy institutions.

Empirical work has moved away from the linear SVAR to capture such features, and it has found, for example, that fiscal multipliers may depend on the state of the economy and on the sign of the change in spending \citep{auerbach2012, barnichon2024}, that the slope of the Phillips curve rises with the level of inflation and with the tightness of the labor market \citep{ball1994, benigno2023s} and that the transmission of oil price shocks may be asymmetric \citep{hamilton2003}. Most of these models, however, need to specify the form of the nonlinearity in advance. Threshold VARs \citep{balke2000}, Markov-switching models \citep{sims2006, hubrich2013}, smooth transition autoregressions \citep{auerbach2012}, time-varying parameter VARs \citep{primiceri2005}, models with non-Gaussian shocks \citep{montesgaldon2022skewed} and SVARs with an occasionally binding constraint on the interest rate at the zero lower bound \citep{mavroeidis2021, aruoba2022} require the researcher to choose the number of regimes and the variable that defines them, the transition function, the law of motion of the parameters, the distribution of the shocks or the constraint.

Each of these models adds one kind of nonlinearity and rules out others, which creates a risk of misspecification when the data contain a different nonlinearity, or several at once. A threshold or smooth-transition VAR lets the responses differ between regimes defined by one variable, but not, on impact, with the size or the sign of the shock. A model with an occasionally binding constraint captures the bound, but not other sources of state dependence, and a time-varying parameter VAR lets the transmission drift over time, but not depend on the size or the sign of the shock. None of these models is general enough to let the data decide which nonlinearities matter, so a nonlinearity outside the assumed form can be missed or attributed to the wrong source, and the conclusions can be sensitive to the specification. %

Against this background, the contribution of this paper is a framework, which we call \textit{Structural Monotonic Flows}, that extends the linear SVAR to nonlinear and state-dependent transmission of the structural shocks, while keeping sign restrictions as the source of their economic identification. In this framework, the mapping from the shocks to the data is unknown, and we learn it from the data. We do not choose a functional form for the nonlinearity, such as a number of regimes or a transition function between them, and we treat the mapping nonparametrically, approximating it with neural networks. The researcher therefore specifies only the distribution of the shocks and the sign restrictions that identify them, as in a linear SVAR, and the data determine, within one model, how the effects of the shocks change with their size, with their sign and with the state of the economy, which reduces the risk of misspecifying the form of the nonlinearity.

A Structural Monotonic Flow generalizes the linear SVAR as follows:
\begin{equation}\label{eq:flow_dgp_intro}
\begin{aligned}
    &\text{Linear SVAR:} &\qquad \bfy_t &= \mathbf{B}\,\bfc_t + \tilde{\bfA}\,\bfeta_t, \\
    &\text{Structural Monotonic Flow:} &\qquad \bfy_t &= \bfG\!\left(\bfA\,\bfeta_t;\, \bfc_t\right).
\end{aligned}
\end{equation}
In both models, the structural shocks $\bfeta_t$ are independent, and the state $\bfc_t$ collects lags of $\bfy_t$ and possibly exogenous variables. In the linear SVAR, the state shifts the data, and the shocks enter through the same impact matrix $\tilde{\bfA}$ in every period, whatever the state and the size of the shocks. The shocks are identified by sign restrictions on the entries of this matrix, which set the direction in which each shock moves each variable on impact. Our model keeps this idea. The shocks are first combined by the structural matrix $\bfA$, on which we impose the same sign restrictions as on $\tilde{\bfA}$, so that its entries determine which shock moves which variable and in which direction. The function $\bfG$ then maps these combinations of shocks into the observed variables, applying to each combination one function whose shape depends on the state. The linear SVAR is the special case in which each of these functions is a straight line whose slope is the same in every state and whose intercept depends linearly on the state. The function $\bfG$ is the unknown part of the model, and we learn each of its functions with a neural network that can approximate any increasing function, estimated together with $\bfA$.

Because the state enters $\bfG$, the shocks and the state can interact. The response to a demand shock can be larger in a boom than in a recession, can grow more than proportionally with the size of the shock, and can differ between positive and negative shocks. Nonlinear macroeconomic models predict these features, and our model can capture them without specifying their form in advance, subject to the monotonicity constraint, to the linear combination of the shocks and to the choice of their distribution. %

The only restriction that we place on $\bfG$ is that each of its functions is increasing in its combination of shocks, in every state. This restriction has two consequences. First, the signs set by $\bfA$ hold on impact for shocks of every size and in every state (global sign restrictions). In a linear SVAR, sign restrictions hold everywhere automatically, because the responses are the same in every state and for every shock size, whereas in a nonlinear model they require a constraint on the functions, which monotonicity provides. Second, since the functions are increasing and $\bfA$ is invertible, the model can be inverted, so the shocks can be recovered from the data and the model has an exact likelihood, as we explain below.

The model has an exact likelihood, even though the function $\bfG$ is unknown, and its estimation brings together two strands of literature that have developed largely in parallel: structural identification in macroeconometrics, which provides the restrictions, such as sign, zero or narrative restrictions, that give the shocks an economic interpretation, and normalizing flows in machine learning, which are neural networks built to be invertible, so that the change-of-variables formula gives their likelihood exactly. Our model is invertible in every state, so in the language of that literature it is a normalizing flow, conditioned on the state, that turns the structural shocks into the data through $\bfA$ and increasing functions. We call it a Structural Monotonic Flow for this reason. The change-of-variables formula then gives the exact likelihood of the data, which we maximize over the parameters of the networks and of $\bfA$, combined with priors centered on a linear model in which the state plays no role.

Our framework also differs from the growing use of neural networks for macroeconomic time series, which makes a different modeling choice. The standard approach in the forecasting literature models the conditional mean of $\bfy_t$ as a flexible function of its past, with additive residuals,
\begin{equation}\label{eq:additive_nn}
    \bfy_t = F_\theta(\bfy_{t-1}, \bfy_{t-2}, \ldots) + \mathbf{u}_t, \qquad \mathbf{u}_t \sim (0, \bfSigma),
\end{equation}
so that the network $F_\theta$ captures the nonlinearity of the \textit{conditional mean}, while the shocks enter \textit{linearly} and \textit{additively}. This is the assumption behind most neural network models trained with a mean squared error (MSE) loss, including recurrent networks, such as LSTMs, and transformers applied to macroeconomic data. The map from the shocks to the data is then the same linear map in every period, so that on impact the effects of a shock do not depend on the state, are proportional to its size and are symmetric in its sign. The network can make the later propagation of a shock depend on the state through the lags, but not its effect on impact. Because the MSE loss targets the conditional mean, these models also leave out the rest of the conditional distribution of the data, which the change-of-variables likelihood of our model covers, including conditional heteroskedasticity and skewness. Finally, the residuals $\mathbf{u}_t$ are reduced-form innovations that mix the contributions of the structural shocks, so a further identification step, such as sign restrictions on a factorization of $\bfSigma$, would still be needed to give them an economic interpretation.

Other nonparametric methods, such as Bayesian Additive Regression Trees \citep[BART;][]{chipman2010, huberrossini2022} and Gaussian processes \citep{hauzenberger2025gp}, have been used to model the conditional mean of a VAR flexibly, while keeping the effects of the structural shocks on impact linear and separate from the nonlinear component. \citet{hauzenberger2025bnn} develop Bayesian neural networks for macroeconomic forecasting in which a network models the conditional mean and the shocks enter additively, with stochastic volatility. \citet{baumeisterhuber2024} forecast tail risks in oil prices with a model of the same form in which BART models the conditional mean, and \citet{clarkhuber2025} propose a VAR augmented with nonlinear factors modeled with regression trees, which improves forecasts and allows the impulse responses to differ with the sign and size of the shock, with the structural shocks identified by sign restrictions on a linear factor structure in the VAR innovations. These approaches share our motivation that linear models may miss economically important features of the data, but because they separate the nonlinear component from the transmission of the shocks, they may miss interactions between the shocks and the state on impact. In our framework, the nonlinearity and the state dependence are in the map from the shocks to the data itself, and the sign restrictions hold for every shock size and in every state.

\paragraph{Main results.} We first show that the method works in three simulated economies: one with a lower bound on the interest rate, one that moves between a low-inflation and a high-inflation state, and one with linear dynamics. The estimated responses are close to the true ones, on impact and over time, and when the truth is linear the method loses little against a linear SVAR.

Second, we show that an extension of the model, in which a separate network sets the variance of each shock as a function of the state, recovers shock variances that change with the state and costs little when they do not.

Finally, we estimate the model on a monthly panel of nine advanced economies, which gives about as many observations as the simulated samples, and report the responses of the United States. A monetary policy tightening lowers industrial production and inflation, and the short-term interest rate rises for several months. Some effects grow more than proportionally with the size of the shock, most clearly that of a monetary tightening on the interest rate. The responses also change with the state. When inflation has been high for a year, as in mid-2022, inflation responds more than three times as strongly on impact as from the average state, in which every variable is at its sample mean. The extension also lets the data choose between two explanations for the changes in their volatility over time: shocks whose variance changes with the state, or shocks of constant variance whose transmission changes with the state. The data prefer the second. Cross-validation switches off the network for the variances, and the estimated shocks have about the same standard deviation in every subperiod of the sample, although the volatility of the data changes a great deal. This differs from much of the literature on VARs with time-varying parameters or regime switching, in which changes in the variances of the shocks account for most of the changes in the data \citep{primiceri2005, sims2006}.

\paragraph{Roadmap.} \Cref{sec:model_overview} presents the model and its impulse responses. \Cref{sec:likelihood} then derives the likelihood of the model, builds the neural networks that the likelihood requires, discusses the identification of the shocks and extends the model to shocks whose variances change with the state. \Cref{sec:uncertainty} describes the estimation protocol that we use in every exercise: a maximum a posteriori estimate with priors centered on a linear model in which the state plays no role, a strength of the prior on the state dependence chosen by cross-validation, and, for the application, uncertainty bands from a moving-block bootstrap. \Cref{sec:montecarlo} tests this protocol on the three simulated economies and on an economy whose shock variances change with the state, and repeats the experiments with different sample sizes. \Cref{sec:application} applies the method to a panel of nine advanced economies, identifying demand, supply and monetary policy shocks in a model of industrial production growth, inflation and a short-term interest rate. \Cref{sec:conclusion} concludes.

\paragraph{Related literature.} This paper is related to several strands of the literature. The use of sign restrictions for SVAR identification was pioneered by \citet{faust1998}, \citet{canova2002} and \citet{uhlig2005}, and \citet{rubio2010} provide an efficient algorithm for drawing the admissible rotations. Subsequent developments include the algorithms of \citet{arias2018} for drawing from the posterior of SVARs identified with sign and zero restrictions, and the combination of sign restrictions with narrative information by \citet{antolin2018}. \citet{baumeisterhamilton2015, baumeisterhamilton2018} develop a Bayesian framework in which the identifying assumptions are treated as informative prior beliefs rather than dogmatic restrictions, allowing the researcher to assess how sensitive the results are to the strength of the identifying assumptions; \citet{baumeisterhamilton2019} apply this framework to revisit the role of oil supply and demand shocks, demonstrating that relaxing the identifying assumptions can substantially alter the conclusions. We extend the sign restriction approach to the nonlinear case by embedding the sign constraints directly into the neural network architecture as monotonicity constraints, guaranteeing that the restrictions hold globally over the entire state space.

Other approaches estimate nonlinear impulse responses directly. \citet{fornigambetti2024} propose nonlinear VMA representations in which the transmission of a shock depends on its sign and size, and the functional approximation method of \citet{barnichon2018} approximates the impulse response, as a function of the horizon, with a few Gaussian basis functions and estimates the moving-average representation directly, which allows positive and negative shocks to have different responses; \citet{barnichon2024} apply it to show that the government spending multiplier depends on the sign of the change in spending and, for spending cuts, on the state of the cycle. In both cases, the form of the nonlinearity, or the states in which it occurs, is specified in advance. Our approach works instead within a fully specified structural model with an exact likelihood, in which networks that can approximate any increasing function learn the form of the nonlinearity.

Local projections \citep{jorda2005} with state-dependent coefficients are the most common way to estimate state-dependent responses in applied work. They regress each variable, at each horizon, on the shock and on its interaction with the state. When the shock itself can move the state, however, as when a large shock pushes the economy from one regime into another, the response to a large shock is no longer a multiple of the response to a small one. A local projection estimates one coefficient for each state and horizon, so the responses that it implies are proportional to the size of the shock, and \citet{goncalves2024} show that these coefficients recover only the response to an infinitesimally small shock, which leaves the state unchanged. \citet{goncalves2026} propose a semiparametric local projection estimator that recovers the responses to shocks of finite size without restricting the form of the nonlinearity. Local projections also take the shock as given, either observed or identified in a first step, and estimate the responses to one shock at a time. Our approach instead recovers all the shocks jointly with sign restrictions, and it computes the responses by simulating the model forward, so that the response to a shock of any size includes the change in the state that the shock itself causes. The price is that our model imposes more structure than a local projection.

In the machine learning literature, normalizing flows were popularized by \citet{rezende2015}, who applied the construction of \citet{tabak2013} to variational inference, and are reviewed by \citet{papamakarios2021}. Flows are mostly used to model complex densities and to generate samples from them, and the variables of the base distribution have no meaning of their own. In our model these variables are the structural shocks, and the object of interest is the map from the data to the shocks, which recovers them. Our contribution on this side is to embed economic identification restrictions, namely sign restrictions enforced through monotonicity, in the architecture of the flow, so that the recovered shocks have an economic interpretation in addition to being statistically independent.

The monotonic network that we use belongs to a long line of work in machine learning. \citet{sill1997} introduced a min-max network with sign-constrained weights, which is monotonic by construction, and proved that it can uniformly approximate any continuous, differentiable monotonic function. \citet{huang2018} build a class of normalizing flows, the neural autoregressive flows, from monotonic networks with positive weights. \citet{wehenkel2019} propose the Unconstrained Monotonic Neural Network (UMNN), which models the derivative of the map with a free-form network whose output is positive and obtains the map by numerical integration, and they use it within autoregressive flows for density estimation. \citet{runje2023} show that constraining the signs of the weights fails with non-saturating activations such as the ReLU, because the network can then only approximate convex functions, and they obtain a universal approximator of continuous monotonic functions by constructing several activations from a single one. \citet{kitouni2023} bound the slope of an otherwise unrestricted network and add each input of interest multiplied by that bound, which makes the network increasing in those inputs. Our architecture belongs to the weight-constrained family, with positive weights obtained through an exponential reparameterization and the $\tanh$ activation, which saturates, so the limitation of non-saturating activations does not arise. This is the simplest of these approaches, and it suffices for our transformations, each of which is a function of a single variable. %

A complementary line of work embeds economic structure in machine learning models without targeting structural shocks. \citet{buckmannpotjagailo2025} survey the literature on economic restrictions in machine learning and highlight two devices: \textit{block-additive models}, which group predictors into economically meaningful blocks and are additive across blocks and flexible within them, and \textit{monotonicity constraints} on the direction of the association between predictors and the target variable. \citet{buckmann2025} implement both in a boosted-tree model of UK inflation, using monotonicity constraints to separate demand-driven from supply-driven contributions and finding a nonlinear Phillips curve relationship between inflation and labor market tightness, and \citet{gouletcoulombe2024} pursues a related strategy with a neural network whose block structure reflects a Phillips curve for the United States. The monotonicity constraints of \citet{buckmann2025} apply to the effects of observed predictors, such as measures of labor market tightness, on a single target variable within a forecasting model, so their demand and supply contributions are the contributions of groups of observed indicators. Our sign restrictions apply to the effects of unobserved structural shocks on all the variables of the system: the model recovers the shocks from the data, the sign restrictions identify them, as in a structural VAR, and the impulse responses show how they propagate and how their effects change with the state.

\paragraph{Notation.} Throughout the paper, we use the following conventions. Scalars are denoted by lowercase letters ($y$, $\eta$, $a$). Vectors are denoted by bold lowercase letters ($\bfy$, $\bfeta$). Matrices are denoted by bold uppercase letters ($\bfA$, $\bfW$). The density of shock $j$ is denoted $p_j$. All logarithms are natural. The notation $f_\theta$ denotes a function parameterized by $\theta$, and $f'$ or $\partial f/\partial y$ denotes its derivative.

\section{The Model}\label{sec:model_overview}

In this section, we first present the model and how to compute its impulse responses. \Cref{sec:likelihood,sec:uncertainty} then show how we estimate it.

\subsection{The structural monotonic flow}\label{subsec:full_model_overview}

We describe a vector of $N$ macroeconomic variables $\bfy_t$ by
\begin{equation}\label{eq:full_model}
    \bfy_t \;=\; \bfG\!\left(\bfA\,\bfeta_t;\; \bfc_t\right), \qquad \bfG(\bfz;\bfc) = \bigl(g_1(z_1;\bfc),\,\ldots,\,g_N(z_N;\bfc)\bigr)',
\end{equation}
which, variable by variable, reads
\begin{equation}\label{eq:elementwise_overview}
    \bfz_t = \bfA\,\bfeta_t, \qquad y_{i,t} = g_i\bigl(z_{i,t};\, \bfc_t\bigr), \quad i = 1, \ldots, N.
\end{equation}
Here $\bfeta_t$ is an $N\times 1$ vector of structural shocks, $\bfA$ is an $N\times N$ matrix, $\bfc_t$ is an $N_c\times 1$ vector of conditioning variables that describes the state of the economy, and each $g_i:\R\times\R^{N_c}\to\R$ is a function of a scalar index, $z_{i,t}$, and of the state. The model rests on the following assumption.

\begin{assumption}\label{ass:model}
The shocks, the state, the matrix $\bfA$ and the functions $g_i$ in \eqref{eq:full_model} satisfy the following conditions.
\begin{enumerate}[label=(\roman*), leftmargin=*]
    \item \emph{Shocks.} The shocks $\eta_{1,t},\ldots,\eta_{N,t}$ are independent of each other and over time. Each shock $\eta_{j,t}$ has mean zero, unit variance and a density $p_j$ that is known up to a few parameters:
    \[
        \bfeta_t \stackrel{\text{i.i.d.}}{\sim} p(\bfeta) = \prod_{j=1}^{N} p_j(\eta_j), \qquad \E[\bfeta_t] = \mathbf{0}, \qquad \E[\bfeta_t\bfeta_t'] = \bfI_N.
    \]
    \item \emph{State.} The state $\bfc_t$ is known before the shocks of period $t$ hit. It collects lags of $\bfy_t$ and, possibly, exogenous variables $\bfx_t$, such as dummies, which the structural shocks do not affect, so that $\bfeta_t$ is independent of $\bfc_t$:
    \[
        \bfc_t = \bfc(\bfy_{t-1},\ldots,\bfy_{t-P},\bfx_t), \qquad p(\bfeta_t \mid \bfy_{t-1},\bfy_{t-2},\ldots,\bfx_t) = p(\bfeta_t),
    \]
    where $P$ is the number of lags and the function $\bfc(\cdot)$, which the researcher chooses, arranges the lags and the exogenous variables into the state vector, for example by stacking them, as in a VAR, or by taking averages of the lags.
    \item \emph{Structural matrix.} The matrix $\bfA$ is invertible, its diagonal entries are equal to $+1$ or $-1$, and the signs of some of its other entries are restricted:
    \[
        \det(\bfA) \neq 0, \quad\; A_{ii} = S_{ii} \in \{-1,+1\}, \quad\; S_{ij}\,A_{ij} > 0 \;\text{if}\; S_{ij} \neq 0, \quad\; i,j = 1,\ldots,N,
    \]
    where $S_{ij}$ is $+1$ or $-1$ if entry $(i,j)$ is restricted to be positive or negative, and $0$ if its sign is not restricted.
    \item \emph{Functions.} For every $i$ and every state $\bfc\in\R^{N_c}$, the function $g_i(\cdot\,;\bfc)$ is continuously differentiable, strictly increasing, with $g_i'(z;\bfc) > 0$ for every $z$, and it maps the real line onto the real line:
    \[
        g_i(\cdot\,;\bfc) \in C^1(\R), \quad\; g_i'(z;\bfc) = \frac{\partial g_i(z;\bfc)}{\partial z} > 0 \;\text{ for all } z\in\R, \quad\; \lim_{z\to\pm\infty} g_i(z;\bfc) = \pm\infty.
    \]
    How $g_i$ depends on $\bfc$ is not restricted.
\end{enumerate}
\end{assumption}

The matrix $\bfA$ combines the shocks of period $t$ into one index per variable, $z_{i,t} = \sum_j A_{ij}\,\eta_{j,t}$, which plays the role of the reduced-form residual of a linear SVAR, and each variable is then a function $g_i$ of its own index, whose shape depends on the state. The functions $g_i$ are the unknown part of the model. We do not specify a functional form for them: in \Cref{sec:likelihood} we approximate their inverses with neural networks, estimated together with $\bfA$, so that neither the form of the nonlinearity nor the number and type of states is chosen in advance.

Part (iv) of \Cref{ass:model}, which requires each function to be strictly increasing in its index in every state, is the only restriction on the functions $g_i$ and the key restriction of the paper. This restriction has two consequences. First, it keeps the sign restrictions on $\bfA$ valid on impact for shocks of every size and in every state, because an increasing function preserves the sign of a change in its argument (\Cref{subsec:signs_overview}). Second, together with the invertibility of $\bfA$, it makes the model invertible in every state, so that the shocks can be recovered from the data, and the likelihood has a closed form (\Cref{prop:likelihood}). How the functions change with the state is unrestricted. The model nests the linear SVAR (\Cref{subsec:linear_svar_overview}), but it is not fully general, because each variable responds to the shocks of the period only through its index; \Cref{subsec:why_index} discusses this structure and what it rules out.

The sign restrictions on $\bfA$ give the shocks their economic interpretation. Consider, for example, an economy with two variables, output growth and inflation, and two shocks. A demand shock raises both output growth and inflation, and an adverse supply shock lowers output growth and raises inflation. With output growth and inflation in the rows, and the demand and supply shocks in the columns, the signs of $\bfA$ are therefore
\[
    \begin{pmatrix} + & - \\ + & + \end{pmatrix}.
\]
As in a linear SVAR, sign restrictions on their own would only set-identify $\bfA$ if the shocks were Gaussian. With non-Gaussian shocks, the likelihood identifies $\bfA$ up to the order and the signs of its columns, which the sign restrictions then fix (\Cref{subsec:A_parameterization}).

Part (iii) of \Cref{ass:model} normalizes the diagonal of $\bfA$, because the scale of each row of $\bfA$ cannot be separated from the scale of the function of the same variable. For any positive numbers $\kappa_1,\ldots,\kappa_N$, the model with the matrix $\diag(\kappa_1,\ldots,\kappa_N)\,\bfA$ and the functions $\tilde g_i(z;\bfc) = g_i(z/\kappa_i;\bfc)$ generates the same data as the model with $\bfA$ and $g_i$, since $\tilde g_i(\kappa_i z_{i,t};\bfc_t) = g_i(z_{i,t};\bfc_t)$ for every value of the index. Fixing each diagonal entry at $+1$ or $-1$, with the sign of the restriction of shock $i$ on variable $i$, selects one model from each such set, and the scale of the effects of the shocks is then carried by the functions $g_i$. The normalization restricts neither the fit nor the responses of the model, as the linear case of the next subsection shows. %

\subsection{The linear SVAR as a special case}\label{subsec:linear_svar_overview}

A linear SVAR is usually written as
\begin{equation}\label{eq:linear_svar_overview}
    \bfy_t = \mathbf{B}\,\bfc_t + \tilde{\bfA}\,\bfeta_t,
\end{equation}
where $\mathbf{B}$ collects the reduced-form coefficients and $\tilde{\bfA}$ is the structural impact matrix, whose entries have the signs given by the sign restrictions. This model is the special case of \eqref{eq:full_model} in which each function is a straight line with the same positive slope in every state and an intercept that depends linearly on the state. Let
\begin{equation}\label{eq:linear_mapping}
    A_{ij} = \frac{\tilde A_{ij}}{|\tilde A_{ii}|}, \qquad g_i(z;\bfc) = \mathbf{b}_i'\bfc + |\tilde A_{ii}|\,z, \qquad i,j = 1,\ldots,N,
\end{equation}
where $\mathbf{b}_i'$ is row $i$ of $\mathbf{B}$. Then $\bfA$ has diagonal entries equal to $\pm1$ and the signs of $\tilde{\bfA}$, each $g_i$ satisfies part (iv) of \Cref{ass:model}, and
\[
    g_i(z_{i,t};\bfc_t) = \mathbf{b}_i'\bfc_t + |\tilde A_{ii}|\sum_{j=1}^{N} A_{ij}\,\eta_{j,t} = \mathbf{b}_i'\bfc_t + \sum_{j=1}^{N} \tilde A_{ij}\,\eta_{j,t},
\]
which is equation $i$ of \eqref{eq:linear_svar_overview}. The slope of the function of variable $i$ is therefore the absolute value of the diagonal entry of the usual impact matrix.

\subsection{Impulse responses and sign restrictions}\label{subsec:signs_overview}\label{subsec:state_dep_irf}

We first look at the effect of a shock on impact, where the sign restrictions apply, and then at its effects over time. Consider a shock $j$ of size $\delta$ in period $t$, with the other shocks of the period unchanged. It moves the index of variable $i$ by $A_{ij}\delta$, and its effect on impact on variable $i$ is
\begin{equation}\label{eq:impact_overview}
    g_i\bigl(z_{i,t} + A_{ij}\,\delta;\; \bfc_t\bigr) \;-\; g_i\bigl(z_{i,t};\; \bfc_t\bigr).
\end{equation}
Since $g_i$ is strictly increasing, this difference has the sign of $A_{ij}\delta$ for every $z_{i,t}$, every state $\bfc_t$ and every $\delta \neq 0$. Note that in a general nonlinear model, a sign restriction on impact would have to be checked in every state and for every size of the shock, whereas in our model it holds by construction.

The magnitude of the effect, however, depends on the slope of $g_i$. For a small shock, the effect is approximately $g_i'(z_{i,t};\bfc_t)\,A_{ij}\,\delta$. In the linear SVAR the slope is the constant $|\tilde A_{ii}|$, while in our model it changes with the state and along the function. In the example of \Cref{subsec:full_model_overview}, if the function of inflation is convex, and steeper after a period of high inflation, an adverse supply shock raises inflation by more in that state, and more than proportionally to its size, while a favorable supply shock of the same size lowers inflation by less than the adverse shock raises it.

A shock also changes the state of the next period, through the lags, so its effects propagate over time. Given the history $\Omega_{t-1}$ of the variables and the path of the exogenous variables, iterating the model forward gives the variables after $h$ periods as a function of the shocks of periods $t$ to $t+h$, $\bfy_{t+h} = \bm{\Psi}_h\bigl(\bfeta_t,\, \bfeta_{t+1:t+h};\, \Omega_{t-1}\bigr)$. Since $\bm{\Psi}_h$ is nonlinear, the response to a shock depends on the history and on the shocks that follow it. We therefore report a generalized impulse response function in the spirit of \citet{koop1996}, which compares the expected path after the shock with the expected path when the shocks of period $t$ are zero,
\begin{equation}\label{eq:girf_def}
\begin{aligned}
    \text{GIRF}_j(h,\delta,\Omega_{t-1}) &=
    \E\!\left[\bfy_{t+h}\,\big|\,\bfeta_t=\delta\,\bfe_j,\,\Omega_{t-1}\right]
    - \E\!\left[\bfy_{t+h}\,\big|\,\bfeta_t=\mathbf{0},\,\Omega_{t-1}\right] \\
    &= \E\!\left[\bm{\Psi}_h(\delta\,\bfe_j, \bfeta_{t+1:t+h};\Omega_{t-1}) - \bm{\Psi}_h(\mathbf{0}, \bfeta_{t+1:t+h};\Omega_{t-1})\right],
\end{aligned}
\end{equation}
where $\bfe_j$ is the $j$-th unit vector and the expectation integrates over the future shocks $\bfeta_{t+1:t+h}$. On impact, the response of variable $i$ is \eqref{eq:impact_overview} at an index of zero, so it satisfies the sign restrictions, while the signs of the responses after impact are not restricted.

A simpler alternative sets the future shocks to zero on both paths, $\bm{\Psi}_h(\delta\,\bfe_j,\mathbf{0};\Omega_{t-1}) - \bm{\Psi}_h(\mathbf{0},\mathbf{0};\Omega_{t-1})$. To see what the average over the future shocks adds, we expand $\bm{\Psi}_h$ to the second order around zero future shocks, which are independent with mean zero and unit variance. When the functions $g_i$ are twice differentiable, as they are with the networks of \Cref{sec:likelihood}, the expansion gives
\begin{equation}\label{eq:girf_expansion}
\begin{aligned}
    \text{GIRF}_j(h,\delta,\Omega_{t-1}) \approx{} & \bm{\Psi}_h(\delta\,\bfe_j,\mathbf{0};\Omega_{t-1}) - \bm{\Psi}_h(\mathbf{0},\mathbf{0};\Omega_{t-1}) \\
    & + \frac{1}{2}\sum_{s=1}^{h}\sum_{k=1}^{N}\left[\frac{\partial^2\bm{\Psi}_h(\delta\,\bfe_j,\mathbf{0};\Omega_{t-1})}{\partial\eta_{k,t+s}^2} - \frac{\partial^2\bm{\Psi}_h(\mathbf{0},\mathbf{0};\Omega_{t-1})}{\partial\eta_{k,t+s}^2}\right].
\end{aligned}
\end{equation}
The last term measures how the shock of period $t$ changes the curvature of the responses to future shocks. It is in general not zero in our model, because the curvature depends on the state and the shock moves the state. If, for example, a shock moves the economy toward a state in which the functions $g_i$ are more convex, future shocks raise the average path by more after the shock than without it, and responses with the future shocks set to zero leave this difference out. We compute the expectations in \eqref{eq:girf_def} as averages over simulated paths of the future shocks (\Cref{alg:irf} in \Cref{app:algorithms}).

\subsection{The single-index structure}\label{subsec:why_index}

We should emphasize that combining the shocks linearly does not make the model linear. Each variable is a nonlinear function of the shocks, $y_{i,t} = g_i\bigl(\sum_j A_{ij}\eta_{j,t};\bfc_t\bigr)$, so the effect of a shock is not proportional to its size whenever $g_i$ is not linear, and it depends on the other shocks of the period, which set the point $z_{i,t}$ at which $g_i$ is evaluated. Each equation is therefore a single-index model, like the probit, which combines the regressors linearly and applies a nonlinear function to the combination, and each unit of a feedforward neural network has the same form.

A more general model would let each variable be an unrestricted function of all the shocks, $y_{i,t} = q_i(\eta_{1,t},\ldots,\eta_{N,t};\bfc_t)$, but we combine the shocks linearly and apply one increasing function per variable for three reasons. First, the sign restrictions remain restrictions on the signs of $\bfA$, as in a linear SVAR, whereas with an unrestricted $q_i$ each sign restriction would bind the derivative $\partial q_i/\partial\eta_j$ at every point, and these restrictions would not, in general, make the model invertible. Second, each function acts on one variable, so the Jacobian in the likelihood reduces to $|\det\bfA|$ and $N$ scalar slopes (\Cref{prop:likelihood}). Third, the shocks remain identified. With unrestricted functions of all the shocks, the data can be transformed into independent components in infinitely many ways \citep{hyvarinen1999, kolesar2025}, whereas a linear combination followed by one increasing function per variable, which the literature on independent component analysis calls a post-nonlinear mixture, has components that can be recovered under the conditions given by \citet{taleb1999} and \citet{achard2005}. We discuss the identification of the shocks in our model in \Cref{subsec:A_parameterization}.

The cost of this structure is that, within a period, each variable responds to the shocks only through its index. For a twice differentiable $g_i$, the cross derivative $\partial^2 y_{i,t}/\partial\eta_{j,t}\,\partial\eta_{k,t} = g_i''(z_{i,t};\bfc_t)\,A_{ij}A_{ik}$ involves the same curvature $g_i''$ for every pair of shocks, so all the squared terms and cross-products of the shocks in the equation of variable $i$ share this curvature, with relative weights fixed by the entries of $\bfA$. Two restrictions follow. In a given state and period, the effect on variable $i$ of a shock $k$ of size $\delta$ equals the effect of a shock $j$ of size $\delta A_{ik}/A_{ij}$, so differences in the nonlinearity of the responses of one variable to different shocks can only come from how far each shock moves the index along the same function. The model also rules out an interaction between two shocks whose separate effects are linear, because a second shock in the same period moves the point at which $g_i$ is evaluated but leaves the shape of the function unchanged. Both restrictions apply within a period. Across periods, the functions change with the state, so the effect of a shock can depend on past shocks and on the state of the economy. The ratio $A_{ik}/A_{ij}$ is, however, the same in every state, and the volatility extension of \Cref{subsec:volatility} relaxes this by letting the relative variances of the shocks change with the state. %

These restrictions still leave room for the nonlinearities that motivate this paper, since the effect of a shock can depend on the state, on its size and on its sign, as nonlinear macroeconomic models predict. We leave more general structures, which raise new problems for invertibility and for identification, to future research.
\section{The Likelihood and the Neural Networks}\label{sec:likelihood}

Having described the model, we now need a way to recover the function $\bfG$ and the matrix $\bfA$ and, with them, the structural shocks. \Cref{subsec:full_likelihood} shows how to derive the likelihood for the model with the change-of-variables formula. This likelihood, which is available in closed form, is one of our key contributions. \Cref{subsec:monotonic_nn,subsec:cond_arch} then build the neural networks that we use to learn the functions $g_i$ and their dependence on the state, \Cref{subsec:A_parameterization} shows how we impose the sign restrictions on $\bfA$ and explains why $\bfA$ is identified, and \Cref{subsec:volatility} finally extends the model to shocks whose variances can change with the state.

\subsection{The likelihood}\label{subsec:full_likelihood}

To estimate the model, we need the density of $\bfy_t$ given the state $\bfc_t$. \Cref{ass:model} only gives us a density for the shocks, which we do not observe and which reach the data through $\bfA$ and through functions that are unknown and change with the state. Still, given our assumptions, the model can be inverted in every state, so once we know $\bfc_t$, each $\bfy_t$ can only come from one vector of shocks. We can therefore apply the change-of-variables formula and obtain the likelihood in closed form.

\begin{proposition}\label{prop:likelihood}
Under \Cref{ass:model}, for every state $\bfc$ the map $\bfeta \mapsto \bfG(\bfA\bfeta;\bfc)$ is a continuously differentiable bijection of $\R^N$, with inverse $\bfy \mapsto \bfA^{-1}\bfG^{-1}(\bfy;\bfc)$, where $\bfG^{-1}(\bfy;\bfc) = \bigl(f_1(y_1;\bfc),\ldots,f_N(y_N;\bfc)\bigr)'$ and $f_i(\cdot\,;\bfc)$ is the inverse of $g_i(\cdot\,;\bfc)$, with derivative $f_i'(y;\bfc) = 1/g_i'\bigl(f_i(y;\bfc);\bfc\bigr) > 0$. The density of $\bfy_t$ given $\bfc_t$ is
\begin{equation}\label{eq:cov_formula}
    p(\bfy_t \mid \bfc_t) \;=\; \prod_{j=1}^{N} p_j(\eta_{j,t}) \cdot \frac{1}{|\det\bfA|} \cdot \prod_{i=1}^{N} f_i'(y_{i,t};\bfc_t), \qquad \bfeta_t = \bfA^{-1}\,\bfG^{-1}(\bfy_t;\bfc_t).
\end{equation}
\end{proposition}

The proof is in \Cref{app:proofs}. The formula separates the three elements of the model. The first factor in \eqref{eq:cov_formula} contains the distribution of the shocks, evaluated at the shocks that produced $\bfy_t$, the second contains the matrix $\bfA$, and the third contains the functions, through the slopes of their inverses. The last two factors together are the absolute value of the Jacobian determinant of the map from the data to the shocks, which corrects for how this map stretches or compresses the space. The determinant takes this simple form because each $f_i$ depends only on its own variable, so that the Jacobian of the map, $\bfA^{-1}\diag(f_1',\ldots,f_N')$, is the product of $\bfA^{-1}$ and a diagonal matrix. The three elements must nevertheless be estimated jointly, because the shocks at which the first factor is evaluated depend on both $\bfA$ and the functions $f_i$.

The formula still leaves the inverse functions $f_i$ unknown. In the linear SVAR they are straight lines, so only their intercepts and slopes have to be estimated, but in our model we do not want to choose their form in advance. We therefore approximate each $f_i$ with a neural network $f_{i,\theta}$, whose input is $y_{i,t}$ and whose dependence on the state we describe in \Cref{subsec:cond_arch}. Neural networks are well suited to this task because they are universal approximators: with enough units, they can approximate any continuous function on a compact set \citep{cybenko1989, hornik1989}. We approximate the inverses $f_i$ directly because the functions $g_i$ enter the likelihood only through them, so the likelihood can be evaluated without inverting the networks, which we need to do only when we simulate the model (\Cref{alg:irf}). Given an observation and its state, the networks give the indices and the matrix $\bfA$ gives the shocks,
\begin{equation}\label{eq:full_inversion}
    \hat z_{i,t} = f_{i,\theta}(y_{i,t};\bfc_t), \quad i = 1,\ldots,N, \qquad \hat{\bfeta}_t = \bfA^{-1}\hat{\bfz}_t ,
\end{equation}
and the logarithm of \eqref{eq:cov_formula} gives the log-likelihood of an observation,
\begin{equation}\label{eq:full_loglik}
    \log p(\bfy_t \mid \bfc_t,\Theta) = \sum_{j=1}^{N}\log p_j\bigl(\hat\eta_{j,t}\bigr) - \log\bigl|\det\bfA\bigr| + \sum_{i=1}^{N}\log f_{i,\theta}'(y_{i,t};\bfc_t),
\end{equation}
where $f_{i,\theta}'$ is the derivative of network $i$ with respect to $y_{i,t}$ at a given state, which has a closed form (\Cref{subsec:monotonic_nn}). Here $\theta$ collects the parameters of the networks, including those through which the state enters (\Cref{subsec:cond_arch}), and the unknown parameters of the densities $p_j$, and together with the off-diagonal entries of $\bfA$ they form the parameter vector $\Theta = (\theta,\bfA)$ that we estimate.\label{subsec:Theta_def}

In the linear SVAR, $f_i(y;\bfc) = (y - \mathbf{b}_i'\bfc)/|\tilde A_{ii}|$, and with Gaussian shocks \eqref{eq:full_loglik} is the log density of $\N\bigl(\mathbf{B}\bfc_t,\ \tilde{\bfA}\tilde{\bfA}'\bigr)$, so that maximizing it reproduces the maximum likelihood estimates of $\mathbf{B}$ and $\tilde{\bfA}\tilde{\bfA}'$ in the Gaussian SVAR \eqref{eq:linear_svar_overview}. The first term of \eqref{eq:full_loglik} is largest when the recovered shocks are zero, where their densities peak, so on its own it would favor large values of $|\tilde A_{ii}|$, which shrink every recovered shock toward zero. The last term, which equals $-\sum_i\log|\tilde A_{ii}|$ in this case, penalizes these large values. In the nonlinear model, the same trade-off between the two terms determines the slope of each network at every point.

The networks must inherit the properties that \Cref{ass:model} implies for the inverse functions. In every state, each network must be strictly increasing in its input, with a positive derivative so that the last term of \eqref{eq:full_loglik} is finite, and it must map the real line onto itself, because the indices can take any real value. \Cref{subsec:monotonic_nn,subsec:cond_arch} construct a network with these properties.

\subsection{A monotonic neural network}\label{subsec:monotonic_nn}\label{subsec:why_monotonic}\label{subsec:endpoint_logit}

We now construct the network $f_{i,\theta}$, the increasing function that maps the observed value of variable $i$ to its index, to which we refer as the \emph{transformation} of the variable. To simplify the notation, we drop the subscript $i$ and leave the introduction of the state to \Cref{subsec:cond_arch}. We build the transformation in two steps. We first construct an auxiliary network $r_\theta$ that is increasing in its input, and we then transform its output so that $f_\theta$ maps the real line onto itself. The auxiliary network is a feedforward network, which alternates affine maps and pointwise activations: starting from $\bm{h}_0 = y$, each hidden layer computes $\bm{h}_{l} = \phi(\bfW^{(l)}\bm{h}_{l-1} + \bm{b}^{(l)})$, where $\phi$ is the activation, and the output is $r_\theta(y) = \mathbf{w}_{\text{out}}'\bm{h}_K + b^{(\text{out})}$. By the chain rule, its derivative with respect to its input is
\begin{equation}\label{eq:jacobian_chain}
    \frac{\partial r_\theta}{\partial y} = \underbrace{\mathbf{w}_{\text{out}}'}_{\text{output}} \cdot \underbrace{\diag\bigl(\phi'(\bfa_K)\bigr) \cdot \bfW^{(K)}}_{\text{layer } K} \cdots \underbrace{\diag\bigl(\phi'(\bfa_1)\bigr) \cdot \bfW^{(1)}}_{\text{layer } 1},
\end{equation}
where $\bfa_l = \bfW^{(l)}\bm{h}_{l-1} + \bm{b}^{(l)}$ are the pre-activations. The derivative is therefore positive everywhere when all the weights are positive and the activation has a positive derivative.

We impose positive weights by writing each weight as the exponential of an unconstrained parameter, element by element,
\begin{equation}\label{eq:pos_weight}
    \bfW_{\text{pos}} \;=\; \exp(\bfW_{\text{raw}}),
\end{equation}
and we optimize over $\bfW_{\text{raw}}$, as we also do for the sign-restricted entries of $\bfA$ (\Cref{subsec:A_parameterization}). The network is then increasing for every value of the parameters. Positive weights could, in principle, also limit the functions that the network can represent, but for a function of one variable they do not: a network with positive weights and a single hidden layer of sigmoid units, of which the $\tanh$ is a rescaled version, can approximate any continuous increasing function on a compact interval arbitrarily well, given enough units \citep[Theorem~3.1]{daniels2010}.

In the hidden layers we use the $\tanh$ as the activation function, whose derivative, $1-\tanh^2(x)$, is always positive. Two other properties make it a natural choice here. The $\tanh$ is convex for negative inputs and concave for positive ones, so positive combinations of $\tanh$ units can be convex over part of their range and concave over another, as a function whose form we do not know in advance may require. It is also bounded, and we will use its limits below to make the transformation cover the whole real line.\footnote{A convex activation, such as the ReLU, would not be suitable, because a network with positive weights could then only approximate convex functions \citep{runje2023}.}

With positive weights and the $\tanh$ activation, we obtain the increasing network
\begin{equation}\label{eq:hybrid}
    r_\theta(y) = \mathbf{w}_{\text{out}}'\,\bm{h}_K, \qquad \bm{h}_l = \tanh\bigl(\bfW_{\text{pos}}^{(l)}\,\bm{h}_{l-1} + \bm{b}^{(l)}\bigr), \quad l = 1,\ldots,K, \qquad \bm{h}_0 = y,
\end{equation}
where the output weights $\mathbf{w}_{\text{out}}$ are positive and sum to one and the output has no constant, two normalizations that do not restrict the transformation that we build below. Since each $\tanh$ unit lies between $-1$ and $1$ and $r_\theta$ is a weighted average of the units in the last layer, $r_\theta$ also lies between $-1$ and $1$, so we cannot use it directly as the transformation. We can, however, compute the limits of $r_\theta$ from its parameters. As $y$ goes to $-\infty$, every unit in the first layer goes to $-1$, because its weights are positive, and as $y$ goes to $+\infty$, every unit in the first layer goes to $+1$. The lower limit $L$ of the network is then its output when all the first-layer units are equal to $-1$, and its upper limit $U$ is its output when they are all equal to $+1$.

We use these limits to map the interval $(L, U)$ onto the real line. Let $\pi_\theta(y) = \bigl(r_\theta(y)-L\bigr)/(U-L)$, which increases from zero to one as $y$ goes from $-\infty$ to $+\infty$. The transformation is the logit of $\pi_\theta$, with $\operatorname{logit}(p)=\log\bigl(p/(1-p)\bigr)$, multiplied by a scale $\omega>0$ and shifted by a location $\gamma$:
\begin{equation}\label{eq:endpoint_logit}
    f_\theta(y) = \gamma + \omega\,\operatorname{logit}\bigl(\pi_\theta(y)\bigr)
    = \gamma + \omega\Big[\log\big(r_\theta(y)-L\big) - \log\big(U-r_\theta(y)\big)\Big].
\end{equation}
We call this construction the \emph{endpoint logit}, because the logit uses the two endpoints of the network. Its derivative,
\begin{equation}\label{eq:endpoint_logit_derivative}
    f_\theta'(y) = \omega\,\frac{r_\theta'(y)\,(U-L)}{\big(r_\theta(y)-L\big)\big(U-r_\theta(y)\big)},
\end{equation}
is positive, and $f_\theta(y)\to\pm\infty$ as $y\to\pm\infty$, so the transformation is a strictly increasing bijection of the real line (\Cref{prop:monotonicity}). The logit also keeps the approximation property of the positive network. With a single hidden layer, $\pi_\theta$ is a mixture of logistic distribution functions, as in the deep sigmoidal flow of \citet{huang2018}. Since such mixtures can approximate any continuous distribution function, $f_\theta$ can approximate any continuous increasing function on a compact interval as the number of units grows.

Far outside the range of the data, all the units in the first layer are close to their limits, and the transformation becomes linear, with the same slope in both tails. This means that the responses to shocks that move a variable far beyond the values observed in the sample are close to linear in the size of the shock, in the same way as natural cubic splines extrapolate linearly beyond their outermost knots.

\subsection{State dependence}\label{subsec:cond_arch}\label{subsec:mono_preservation}

Next, we introduce the state into the monotonic network of \Cref{subsec:monotonic_nn}, so that the transformation of each variable, and with it the effects of the shocks, can change from one state to another. For this, the transformation must remain increasing in $y_t$ in every state, but the way in which it depends on the state should be unrestricted. The simplest option would be to add the state as a further input of the monotonic network. The positive weights, however, would then apply to the state too, and each of its elements could move the recovered index in only one direction: higher inflation in the previous period would always raise the index that corresponds to a given value of $y_t$, whatever the rest of the state.

We therefore let the state enter through the parameters of the monotonic network. A second network, the \emph{conditioner}, makes some of these parameters functions of the state, as the conditioners of autoregressive flows do \citep[Section~3.1]{papamakarios2021}, for example in the neural autoregressive flows of \citet{huang2018}. In our model, the conditioner takes the state $\bfc_t$ as its input and returns two sets of parameters for each hidden layer $l$: shifts $\bfmu_l(\bfc_t)$, which replace the constants $\bm{b}^{(l)}$ in \eqref{eq:hybrid}, and log scales $\bm{s}_l(\bfc_t)$, whose exponentials multiply the weighted sums $\bfW^{(l)}_{\text{pos}}\bm{h}_{l-1}$. It also returns the location $\gamma(\bfc_t)$ and the scale $\omega(\bfc_t) > 0$ of the endpoint logit. Hidden layer $l$ then computes
\begin{equation}\label{eq:affine_cond}
    \bm{h}_{l} = \phi\!\left(\bigl(\bfW^{(l)}_{\text{pos}}\,\bm{h}_{l-1}\bigr) \odot \exp\bigl(\bm{s}_l(\bfc_t)\bigr) + \bfmu_l(\bfc_t)\right),
\end{equation}
where $\odot$ denotes element-wise multiplication. The positive weights $\bfW^{(l)}_{\text{pos}}$ and $\mathbf{w}_{\text{out}}$ do not depend on the state, but the limits $L$ and $U$ now do, because they are computed from the parameters of the network.

\begin{figure}[t]
\centering
\begin{tikzpicture}[
    node distance=1.8cm and 2.5cm,
    block/.style={rectangle, draw, rounded corners, minimum height=1cm, minimum width=2.5cm, align=center, fill=blue!8},
    condblock/.style={rectangle, draw, rounded corners, minimum height=1cm, minimum width=2.5cm, align=center, fill=orange!12},
    io/.style={rectangle, minimum height=0.8cm, align=center, font=\bfseries},
    arr/.style={-{Stealth[length=2.5mm]}, thick},
    parr/.style={-{Stealth[length=2.5mm]}, thick, dashed, color=orange!70!black},
]
\node[io] (yt) {$y_t$};
\node[block, right=1.5cm of yt] (layer1) {Monotonic\\Layer 1};
\node[block, right=of layer1] (layer2) {Monotonic\\Layer 2};
\node[io, right=1.5cm of layer2] (eta) {$\hat z_t$};

\node[io, below=2.5cm of yt] (ct) {$\bfc_t$};
\node[condblock, right=1.5cm of ct] (cond) {Conditioner\\(unconstrained network)};

\node[io, above right=0.8cm and 0.5cm of cond, font=\small, color=orange!70!black] (p1) {$\bfmu_1,\, \bm{s}_1$};
\node[io, right=2.5cm of p1, font=\small, color=orange!70!black] (p2) {$\bfmu_2,\, \bm{s}_2$};

\draw[arr] (yt) -- (layer1);
\draw[arr] (layer1) -- (layer2);
\draw[arr] (layer2) -- (eta);

\draw[arr] (ct) -- (cond);

\draw[parr] (cond) -- (p1.south west);
\draw[parr] (p1) -- (layer1);
\draw[parr] (cond.east) -- ++(1,0) |- (p2.south west);
\draw[parr] (p2) -- (layer2);

\node[above=0.3cm of layer1, font=\footnotesize\itshape, color=blue!60!black] {positive weights};
\node[above=0.3cm of layer2, font=\footnotesize\itshape, color=blue!60!black] {positive weights};
\node[below=0.3cm of cond, font=\footnotesize\itshape, color=orange!60!black] {no monotonicity constraint};
\end{tikzpicture}
\caption{The monotonic network and the conditioner for one variable}\label{fig:conditioner_diagram}
\vspace{0.3em}
{\footnotesize Notes: The monotonic network (blue) maps the observation $y_t$ to its index $\hat z_t$ through layers with positive weights. The conditioner (orange) is an unconstrained network that reads the state $\bfc_t$ and returns the shifts $\bfmu_l$ and the log scales $\bm{s}_l$ of each layer. The endpoint logit \eqref{eq:endpoint_logit}, whose location and scale the conditioner also sets, is not shown.}
\end{figure}
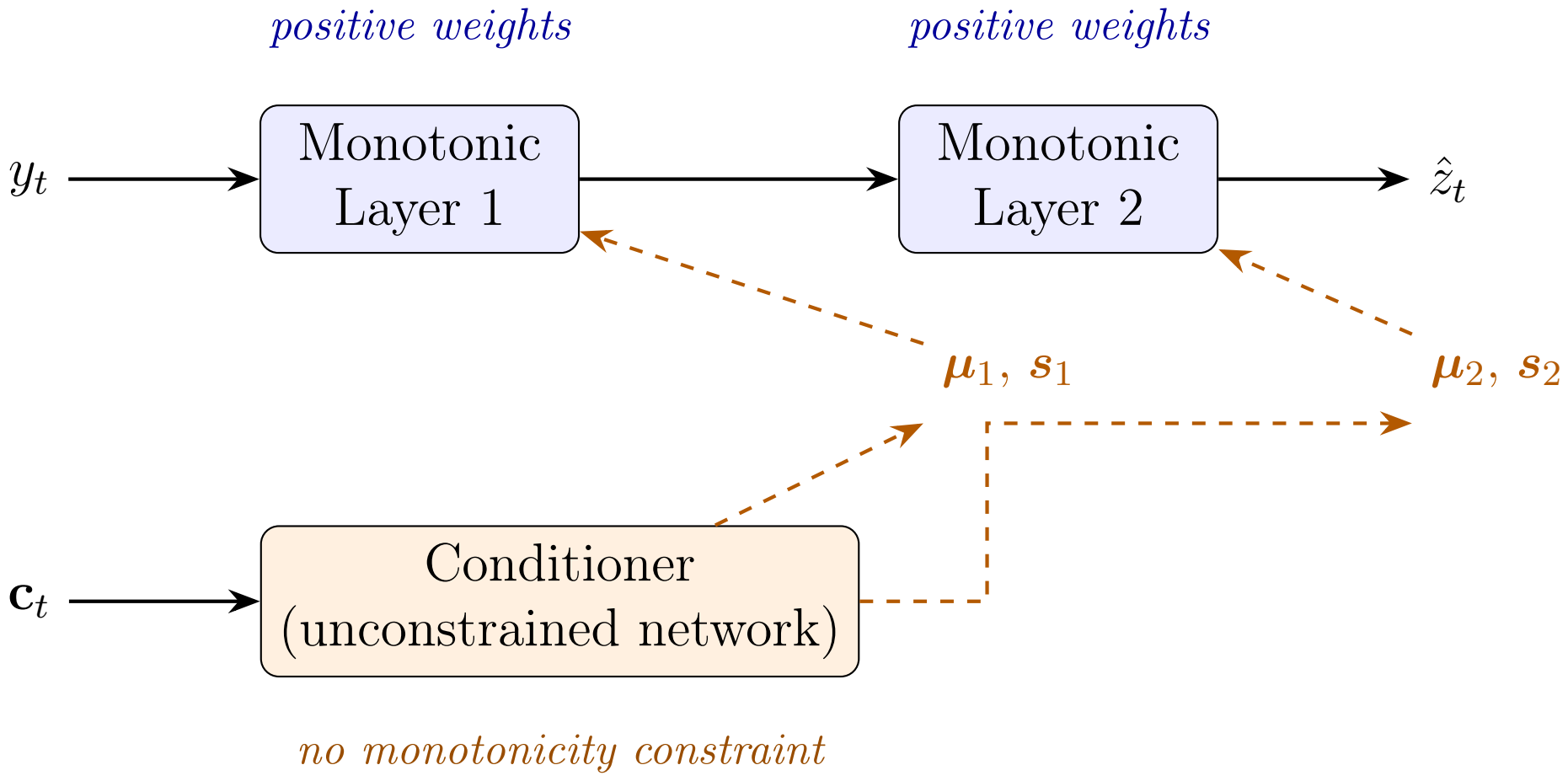

The parameters that the conditioner returns therefore determine which increasing function the monotonic network computes in each state. The conditioner is an unrestricted feedforward network, so these parameters can depend on the state in any way. Whatever it returns, the transformation remains increasing in $y_t$, because the shifts only move the units and the scales are positive (\Cref{prop:monotonicity}), so the sign restrictions hold in every state. \Cref{fig:conditioner_diagram} shows how the two networks are connected.

In this way, the state can shift and stretch the transformation, and the model becomes state dependent. The shifts move the curve of each unit along the $y$ axis, so the same value of $y_t$ can correspond to a different index in each state, as in a linear VAR, where the lags change the mean of each variable. The scale factors stretch or compress these curves, which makes the transformation flatter in some states and steeper in others. This slope determines the size of the responses, because the function $g$ is the inverse of the transformation: where the transformation is flatter, the same change in the index corresponds to a larger change in the variable, so the same shock has a larger effect.

We can illustrate both roles with a conditional location-scale model, in which both the mean and the variance of a variable change with the state. Let
\begin{equation}\label{eq:loc_scale_dgp}
    y_t = \beta\, x_t + (1 + \zeta\, x_t^2)\,\eta_t, \qquad \eta_t \sim \N(0,1),
\end{equation}
where $x_t$ is an element of the state and $\zeta > 0$. For every value of $x_t$, the inverse $\eta_t = (y_t - \beta x_t)/(1 + \zeta x_t^2)$ is linear and increasing in $y_t$, while its dependence on $x_t$ is nonlinear and non-monotonic, which a network that received $x_t$ as an input with positive weights could not represent. A single linear unit with weight one, $\hat\eta_t = y_t\exp\bigl(s(x_t)\bigr) + \mu(x_t)$, represents the inverse exactly when the conditioner returns $\exp\bigl(s(x_t)\bigr) = 1/(1+\zeta x_t^2)$ and $\mu(x_t) = -\beta x_t/(1+\zeta x_t^2)$. The scale factor then captures the conditional standard deviation and the shift the conditional mean, and the log-likelihood \eqref{eq:full_loglik} is the log density of $\N\bigl(\beta x_t, (1+\zeta x_t^2)^2\bigr)$. With the shift alone, the unit could only capture the conditional mean.

\begin{figure}[t]
\centering
\includegraphics[width=\textwidth]{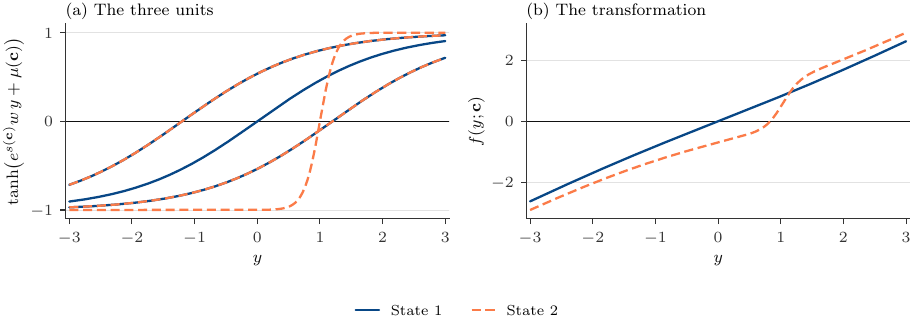}
\caption{How the conditioner changes the transformation with the state}\label{fig:conditioner_states}
\vspace{0.3em}
{\footnotesize Notes: An endpoint logit with one hidden layer of three $\tanh$ units, output weights of one third, location $0$ and scale $1$. Panel (a): the three units in two states; in the second state the conditioner moves the middle unit to $y=1$ and makes it eight times steeper, and leaves the other two unchanged. Panel (b): the resulting transformation $f(y;\mathbf{c})$ in the two states.}
\end{figure}

In the previous example, the transformation is, however, a straight line in every state, so the effect of a shock depends on the state but is always proportional to the size of the shock. Our networks are more general, because they combine several S-shaped units and the conditioner shifts and stretches each of them separately. The transformation can therefore bend, and it can do so at different values of the variable in different states. \Cref{fig:conditioner_states} illustrates this with a single layer of three units. In the first state, the three curves are flat and spread out, and together they give a transformation that is close to a straight line, so the responses are almost proportional to the size of the shock. In the second state, the conditioner moves the middle curve to $y=1$ and makes it steeper, and the transformation becomes much steeper around that value. The variable then responds little to the shocks when it is close to $y=1$, so a shock that pushes it from zero toward that value has a smaller effect than a shock of the same size in the opposite direction. With several layers, each layer combines the curves of the previous one in the same way, which allows for more complex shapes.

With the conditioner, each transformation is a conditional transformation function in the sense of \citet{hothorn2014, hothorn2018}, who model the distribution of a variable given a set of covariates by mapping the variable into a known distribution with an increasing transformation that depends on the covariates. In our model, the covariates are the variables in the state $\bfc_t$, and the known distribution is the distribution of the index $z_{i,t}$, which depends on the matrix $\bfA$ and on the distribution of the shocks.

\subsection{Sign restrictions and identification of \texorpdfstring{$\bfA$}{A}}\label{subsec:A_parameterization}

With the networks in place, we turn to the matrix $\bfA$. We first show how we impose the sign restrictions in the estimation, and we then explain why the signs alone do not identify $\bfA$ and how non-Gaussian shocks can help.

The diagonal entries of $\bfA$ are fixed at $\pm1$ by the normalization of \Cref{subsec:full_model_overview}, so only the off-diagonal entries have to be estimated. We write each of them as a function of an unconstrained parameter $\alpha_{ij}$,
\begin{equation}\label{eq:A_entries}
    A_{ij} =
    \begin{cases}
        \exp(\alpha_{ij}) & \text{if } S_{ij} = +1,\\
        -\exp(\alpha_{ij}) & \text{if } S_{ij} = -1,\\
        \alpha_{ij} & \text{if } S_{ij} = 0,
    \end{cases}
    \qquad i \neq j,
\end{equation}
where $S_{ij}$ is the sign restriction on entry $(i,j)$ in part (iii) of \Cref{ass:model}, and the optimizer estimates the parameters $\alpha_{ij}$ together with the parameters $\theta$ of the networks. As with the weights of the networks, the exponential makes the restriction hold for every value of the parameter.

This direct parameterization differs from the standard approach to sign-restricted SVARs \citep{uhlig2005, rubio2010, arias2018}, in which one estimates the reduced-form covariance matrix $\bfSigma$, computes a factor of it, typically the Cholesky factor $\bfSigma^c$, and then searches over orthogonal rotation matrices $\bfQ$ for those that produce an impact matrix $\bfSigma^c\bfQ$ with the desired signs. In our model the signs are built into the parameterization, so there is no need to draw rotations and check the restrictions. In this respect, our approach is closer to that of \citet{baumeisterhamilton2015, baumeisterhamilton2018}, who also work with the structural parameters directly instead of drawing rotations. They place priors on the matrix of contemporaneous coefficients, which describes how the variables depend on one another within the period, and \citet{baumeisterhamilton2018} also on the impact effects implied by its inverse, while we estimate the matrix $\bfA$, which describes how the shocks affect the index of each variable on impact. %

Building the signs into $\bfA$ does not, however, identify it. The standard approach searches over rotations because, with Gaussian shocks, the models $\bfy_t = \mathbf{B}\bfc_t + \tilde{\bfA}\bfeta_t$ and $\bfy_t = \mathbf{B}\bfc_t + (\tilde{\bfA}\bfQ)(\bfQ'\bfeta_t)$ generate the same distribution of the data for any orthogonal matrix $\bfQ$, since the Gaussian density depends only on the length of $\bfeta_t$. Sign restrictions rule out many of these rotations but in general leave a set of admissible ones, so the structural matrix is only set-identified \citep{uhlig2005, rubio2010, arias2018}. The functions $g_i$ do not solve this problem in our model. Replacing $\bfA$ by $\bfA\bfQ$ and $\bfeta_t$ by $\bfQ'\bfeta_t$ leaves every index $z_{i,t}$, and therefore every observation, unchanged, and the rescaling of the rows that restores the normalization of the diagonal is absorbed by the functions $g_i$, as in \Cref{subsec:full_model_overview}. With Gaussian shocks, $\bfA$ would therefore be only set-identified in our model too.

To identify $\bfA$, we therefore assume that at most one of the shocks is Gaussian, the usual condition in independent component analysis \citep{comon1994}. Under this condition, the densities $p_j$ can belong to any parametric family, and in \Cref{subsec:map} we use a Student-$t$ distribution. To see why this condition identifies $\bfA$ when the functions are known, let $\bfQ$ be an orthogonal matrix and let $p(\bfeta)=\prod_j p_j(\eta_j)$ be the joint density of the shocks. Replacing $\bfA$ by $\bfA\bfQ$ changes the recovered shocks from $\bfeta_t$ to $\bfQ'\bfeta_t$ and leaves the sum of the last two terms of \eqref{eq:full_loglik} unchanged, so the log-likelihood changes only through its first term. The vector $\bfQ'\bfeta_t$ has the density $q(\mathbf{u}) = p(\bfQ\mathbf{u})$, and for any density $\tilde p = \prod_j \tilde p_j$ that the model could assign to it, the information inequality gives
\[
    \E\bigl[\log \tilde p(\bfQ'\bfeta_t)\bigr] \;\le\; \E\bigl[\log q(\bfQ'\bfeta_t)\bigr] \;=\; \E\bigl[\log p(\bfeta_t)\bigr],
\]
with equality only if $\tilde p = q$, which requires the elements of $\bfQ'\bfeta_t$ to be independent. When at most one shock is Gaussian, this is the case only if $\bfQ = \mathbf{P}\bfD$, where $\mathbf{P}$ is a permutation matrix and $\bfD$ is a diagonal matrix with entries $\pm1$ \citep[Theorem~11]{comon1994}. Every other rotation therefore lowers the expected log-likelihood, and the likelihood identifies $\bfA$ up to the order and the signs of its columns.

However, the previous argument takes the functions $g_i$ as given, while in our model we estimate them together with $\bfA$. One could then ask whether a different matrix, combined with different functions, would fit the data equally well. In a given state, our model is a post-nonlinear mixture (\Cref{subsec:why_index}). Since each function acts on a single variable, it cannot undo the way in which a wrong matrix mixes the shocks across variables, and the recovered shocks are independent only if the matrix is the true one, up to the order and the signs of its columns. \citet{taleb1999} prove this result under a restriction on the densities of the shocks, and \citet{achard2005} show that this restriction can be removed when every variable responds to at least two shocks. Besides the assumption that at most one shock is Gaussian, this is the main condition for identification, and the sign restrictions guarantee it in our experiments and in the application. The matrix $\bfA$ is therefore identified even though the functions are unknown. Once $\bfA$ is identified, so is each function $g_i$: the index $z_{i,t}$ has a known distribution, which does not depend on the state, and only one increasing function maps it into the distribution of $y_{i,t}$ in a given state, as in the transformation models of \citet{hothorn2014, hothorn2018}.

The sign restrictions then settle the order and the signs of the columns, and with them the economic interpretation of each shock. In the example of \Cref{subsec:full_model_overview}, a demand shock moves output growth and inflation in the same direction, while a supply shock moves them in opposite directions, so neither can be mistaken for the other, and the signs of the diagonal entries set the direction of each shock. With more shocks, the same holds as long as no column of $\bfA$, with its own or with the opposite sign, satisfies the restrictions of another column, as is the case for all the restrictions that we use.

Our approach belongs to a growing literature that identifies structural VARs from the non-Gaussian features of the data. \citet{lanne2010} show that non-normal errors, modeled as a mixture of normal distributions, can identify a structural VAR, and \citet{lanne2017} show that a structural VAR whose shocks are independent and at most one of which is Gaussian is identified without further restrictions. Other papers estimate these models by pseudo-maximum likelihood \citep{gourieroux2017} or by the generalized method of moments with higher-order moments \citep{lanneluoto2021, keweloh2021}. In oil markets, for example, \citet{braun2023} uses non-Gaussianity to measure the importance of supply and demand shocks for oil prices, and \citet{lutkepohl2026} find that a shock identified from non-Gaussianity closely matches an oil supply news shock identified with an external instrument. Like us, \citet{drautzburg2023} combine sign restrictions with the independence of the shocks, and they use independence to narrow the set of rotations that the sign restrictions admit. \citet{kolesar2025} show that identification from non-Gaussianity relies on the linearity of the structural VAR: with unrestricted nonlinear functions, independent non-Gaussian shocks carry essentially no identifying information, and procedures that assume linearity can be strongly biased under small departures from it. Our model keeps the identifying power of non-Gaussianity under nonlinearity because it restricts the functions to the post-nonlinear mixture of \Cref{subsec:why_index}, and it estimates them jointly with $\bfA$. As with other methods that identify structural VARs from non-Gaussianity, how much the data reveal about $\bfA$ in finite samples depends, of course, on how far the shocks are from Gaussian \citep{montielolea2022}.

\subsection{Shocks whose variances change with the state}\label{subsec:volatility}

Finally, we extend the model so that the variances of the structural shocks can change with the state, which allows one shock to be typically larger than another in some states and smaller in others. The baseline model of \Cref{sec:model_overview} does not allow for this. Each shock has the same distribution in every period, and the state changes only how a shock of a given size is transmitted, through the conditioner of \Cref{subsec:cond_arch}. A large literature finds, however, that the volatility of macroeconomic shocks changes over time, and models it with stochastic volatility in VARs and DSGE models \citep{cogley2005, primiceri2005, justiniano2008} or with regimes in the variances of the shocks \citep{sims2006}. In our model, we keep parts (iii) and (iv) of \Cref{ass:model} and write the structural shocks as
\begin{equation}\label{eq:vol_model}
    \bfeta_t = \boldsymbol{\Lambda}(\bfc_t)^{1/2}\,\bfvarepsilon_t, \qquad \boldsymbol{\Lambda}(\bfc) = \diag\bigl(\lambda_1(\bfc),\ldots,\lambda_N(\bfc)\bigr), \qquad \lambda_j(\bfc) > 0,
\end{equation}
where the standardized shocks $\bfvarepsilon_t$ take the place of $\bfeta_t$ in parts (i) and (ii) of \Cref{ass:model}, so they are independent of each other, over time and of the state, with mean zero, unit variance and the densities $p_j$ of the baseline model. Given the state, the structural shocks are still independent of each other and have mean zero, but their variances now change with the state,
\[
    \E[\bfeta_t \mid \bfc_t] = \mathbf{0}, \qquad \Var(\bfeta_t \mid \bfc_t) = \boldsymbol{\Lambda}(\bfc_t),
\]
while in the baseline model $\boldsymbol{\Lambda}(\bfc) = \bfI_N$ in every state.

With the extension, the state affects the economy in two ways. The model becomes $\bfy_t = \bfG\bigl(\bfA\,\boldsymbol{\Lambda}(\bfc_t)^{1/2}\bfvarepsilon_t;\,\bfc_t\bigr)$, so the index of variable $i$ is $z_{i,t} = \sum_j A_{ij}\sqrt{\lambda_j(\bfc_t)}\,\varepsilon_{j,t}$, and the marginal effect of a standardized shock on impact is
\begin{equation}\label{eq:vol_effect}
    \frac{\partial y_{i,t}}{\partial \varepsilon_{j,t}} = g_i'(z_{i,t};\bfc_t)\,A_{ij}\,\sqrt{\lambda_j(\bfc_t)}.
\end{equation}
The slope $g_i'$, which changes with the state through the conditioner, determines how a shock of a given size is transmitted to variable $i$, and it is common to all the shocks. The standard deviation $\sqrt{\lambda_j(\bfc_t)}$ determines how large shock $j$ typically is in that state, and it is common to all the variables. Since the standard deviations are positive, the matrix $\bfA\,\boldsymbol{\Lambda}(\bfc)^{1/2}$ has the same signs as $\bfA$, and the sign restrictions continue to hold on impact in every state and for shocks of every size.

Not every change in the variances can, however, be told apart from changes in the rest of the model. To see which part of the variances the data can identify, we write the extended model, in a given state, in the form of the baseline model. Since $\boldsymbol{\Lambda}(\bfc)$ is diagonal and each function acts on a single index,
\begin{equation}\label{eq:vol_equivalence}
\begin{gathered}
    \bfG\bigl(\bfA\,\boldsymbol{\Lambda}(\bfc)^{1/2}\bfvarepsilon;\,\bfc\bigr) = \bfG^{*}\bigl(\bfA^{*}(\bfc)\,\bfvarepsilon;\,\bfc\bigr), \\
    \bfA^{*}(\bfc) = \boldsymbol{\Lambda}(\bfc)^{-1/2}\bfA\,\boldsymbol{\Lambda}(\bfc)^{1/2}, \qquad g_i^{*}(z;\bfc) = g_i\bigl(\sqrt{\lambda_i(\bfc)}\,z;\,\bfc\bigr).
\end{gathered}
\end{equation}
The entries of the new matrix are $A^{*}_{ij}(\bfc) = A_{ij}\sqrt{\lambda_j(\bfc)/\lambda_i(\bfc)}$, so it has the same diagonal and the same signs as $\bfA$, and in each state the extended model satisfies \Cref{ass:model} with the matrix $\bfA^{*}(\bfc)$ and the functions $g_i^{*}$. By the arguments of \Cref{subsec:A_parameterization}, the data identify this matrix and these functions, which leaves two features of the variances undetermined. First, the matrix depends on the variances only through their ratios, so multiplying all the variances of a state by the same factor leaves it unchanged, and the functions $g_i$ can absorb the change of scale. Second, multiplying the variance of each shock $j$ by a constant $\kappa_j > 0$ in every state has the same effect on $\bfA^{*}(\bfc)$ as replacing $A_{ij}$ by $A_{ij}\sqrt{\kappa_j/\kappa_i}$, which gives another matrix with the same diagonal and the same signs. We therefore impose two normalizations,
\begin{equation}\label{eq:vol_normalization}
    \sum_{j=1}^{N}\log\lambda_j(\bfc) = 0 \;\text{ for every } \bfc, \qquad\quad \lambda_j(\mathbf{0}) = 1, \quad j = 1,\ldots,N,
\end{equation}
where $\bfc = \mathbf{0}$ is the average state. Since we standardize the data before estimation (\Cref{subsec:map}), this is the state in which the lags are at their sample means and any exogenous variables are at zero. With the first, the variances measure the size of each shock relative to the others. With the second, $\bfA^{*}(\mathbf{0}) = \bfA$, so $\bfA$ is the matrix of the average state, in which the shocks keep the unit variance that they have in the baseline model.

We approximate the log variances with a new network $\mathbf{v} = (v_1,\ldots,v_N)$, which takes the state as its input and which we call the \emph{volatility network}. To impose the two normalizations, we subtract from each output its value in the average state and then the average across shocks,
\begin{equation}\label{eq:vol_network}
    \log\lambda_j(\bfc) = \tilde v_j(\bfc) - \frac{1}{N}\sum_{k=1}^{N} \tilde v_k(\bfc), \qquad \tilde v_j(\bfc) = v_j(\bfc) - v_j(\mathbf{0}).
\end{equation}
Since the network gives the logarithms of the variances, the variances are positive for every value of its parameters, and its weights do not have to be restricted.

Neural networks have already been used to model variances. \citet{gouletcoulombe2026volatility} forecast macroeconomic variables with a network that has separate blocks for the mean and for the variance, and in \citet{montesgaldon2026deeppi} a network drives the volatility of inflation surprises in a model of trend inflation. In both papers the network models the variance of the errors with which a variable is predicted, while in our model it models the variances of the structural shocks.

The variances are functions of past observations, through the state, as in GARCH models \citep{bollerslev1986}, so the likelihood keeps its closed form. In stochastic volatility models, by contrast, the log variances follow their own random process and have to be filtered from the data. In a given state, $\bfA\,\boldsymbol{\Lambda}(\bfc_t)^{1/2}$ is an invertible matrix, so the change of variables of \Cref{prop:likelihood} applies with this matrix in place of $\bfA$ and with $\bfvarepsilon_t$ in place of $\bfeta_t$. The recovered standardized shocks are $\hat\varepsilon_{j,t} = \hat\eta_{j,t}/\sqrt{\lambda_j(\bfc_t)}$, and the determinant does not change, because the first normalization implies
\[
    \bigl|\det\bigl(\bfA\,\boldsymbol{\Lambda}(\bfc_t)^{1/2}\bigr)\bigr| = |\det\bfA|\,\prod_{j=1}^{N}\sqrt{\lambda_j(\bfc_t)} = |\det\bfA|.
\]
The log-likelihood of an observation is therefore
\begin{equation}\label{eq:vol_loglik}
    \log p(\bfy_t \mid \bfc_t,\Theta) = \sum_{j=1}^{N}\log p_j\!\left(\frac{\hat\eta_{j,t}}{\sqrt{\lambda_j(\bfc_t)}}\right) - \log\bigl|\det\bfA\bigr| + \sum_{i=1}^{N}\log f_{i,\theta}'(y_{i,t};\bfc_t),
\end{equation}
which differs from \eqref{eq:full_loglik} only in that each recovered shock is divided by its standard deviation in the state $\bfc_t$. We estimate the parameters of the volatility network together with the rest of $\Theta$, with the estimator of \Cref{sec:uncertainty}.

The extension also changes what we mean by the size of a shock in the impulse responses, because the standard deviation of each shock now depends on the state. We measure the size in standard deviations of the state in which the shock hits, so that a shock of one standard deviation is a typical shock in that state, and the responses reflect both its transmission and its typical size. A shock of $\delta$ standard deviations sets $\bfvarepsilon_t = \delta\,\bfe_j$, so that $\eta_{j,t} = \delta\sqrt{\lambda_j(\bfc_t)}$, and the generalized impulse response \eqref{eq:girf_def} becomes
\begin{equation}\label{eq:vol_girf}
    \text{GIRF}_j(h,\delta,\Omega_{t-1}) =
    \E\!\left[\bfy_{t+h}\,\big|\,\bfvarepsilon_t=\delta\,\bfe_j,\,\Omega_{t-1}\right]
    - \E\!\left[\bfy_{t+h}\,\big|\,\bfvarepsilon_t=\mathbf{0},\,\Omega_{t-1}\right],
\end{equation}
where the expectation integrates over the future standardized shocks $\bfvarepsilon_{t+1:t+h}$, and each future shock is scaled by its standard deviation in the state that the simulated path has reached.
\section{Estimation and Inference}\label{sec:uncertainty}

\Cref{sec:likelihood} derived the likelihood of the model and constructed the networks that enter it. We now describe how we estimate the parameters of those networks, together with the matrix $\bfA$, and how we measure the uncertainty around the estimated impulse responses. To estimate the parameters, we compute a maximum a posteriori (MAP) estimate, which adds to the log-likelihood a prior that shrinks the estimate toward a linear model in which the state plays no role. The estimation follows a protocol that fixes in advance the distribution of the shocks, the center of the prior, the architecture of the networks and the optimizer, and that lets the data choose how strongly the prior restricts the amount of state dependence. Hence, the protocol can be applied to a new dataset without further tuning. We use the same protocol in the Monte Carlo experiments of \Cref{sec:montecarlo} and in the empirical application of \Cref{sec:application}, so the experiments evaluate the same estimator that we apply to the data. \Cref{subsec:map} presents the estimator, \Cref{subsec:prior_choice} explains how we choose the strength of the prior on the conditioner, and \Cref{subsec:bootstrap} describes the bootstrap that gives the uncertainty bands of the application.

\subsection{The point estimate}\label{subsec:map}

The log-likelihood \eqref{eq:full_loglik} depends on the densities $p_j$ of the shocks, which \Cref{sec:likelihood} left general. In all the exercises of this paper, we assume that each $p_j$ is a Student-$t$ density with $\nu_j > 2$ degrees of freedom, scaled to unit variance, and we estimate $\nu_j$ together with the other parameters. This density is not Gaussian, as identification requires, and it allows for fat tails. The Student-$t$ density is also convenient because it has a closed form, which makes the likelihood easy to evaluate and the estimation fast. However, other non-Gaussian densities can be used in the same way, and we leave this for further research.

With this choice, the log-likelihood is fully specified, and we can estimate the parameters $\Theta = (\theta,\bfA)$ of \Cref{subsec:Theta_def}. Since the networks have many parameters, however, maximizing the log-likelihood alone would also fit the noise in the sample. We therefore add a Gaussian prior on the parameters, which acts as a regularization term, and compute the MAP estimate,
\begin{equation}\label{eq:map_objective}
    \hat\Theta \;=\; \arg\min_\Theta \left[\,-\sum_{t=1}^{T} \log p(\bfy_t \mid \bfc_t,\Theta) \;+\; \sum_{k}\frac{(\Theta_k - \Theta^*_k)^2}{2\sigma_k^2}\right],
\end{equation}
where the sum runs over the unconstrained parameters in which we write $\Theta$, such as $\bfW_{\text{raw}}$ in \eqref{eq:pos_weight} and $\alpha_{ij}$ in \eqref{eq:A_entries}, and $\Theta^*_k$ and $\sigma_k$ are the prior mean and the prior standard deviation of parameter $k$. The second term is a ridge penalty that pulls each parameter toward its prior mean. The first term grows with the sample size and dominates when the data are informative about a parameter, while the parameters about which the data say little stay close to their prior means.

The center of the prior is therefore the model to which the estimate returns when the data are not informative. We choose for it the simplest model that our framework contains, a linear model in which the state plays no role. We standardize each variable to mean zero and unit variance before estimation, and we set the prior means of the parameters of the transformations so that each transformation is the identity, or very close to it, over the range of the standardized data. The prior means of the weights of the conditioner on the state are zero, so that the transformations are also the same in every state (\Cref{app:alg_map}). At the center of the prior, the model is then $\bfy_t = \bfA\bfeta_t$ for the standardized data, and the estimate includes the effects of the lags, the nonlinearities and the state dependence only as far as the data support them. In this sense, the prior plays a role similar to that of the Minnesota prior, which shrinks the coefficients of a VAR toward a simple benchmark \citep{litterman1986}.

How far the estimate can move away from this benchmark depends on the prior standard deviations. The most important one for our purposes is that of the conditioner, which we denote by $\sigma$, because it governs how much the transformations, and with them the responses, can change with the state. This is also the part of the model where overfitting is most likely, since only part of the sample is informative about each state. We therefore choose $\sigma$ by cross-validation, as we explain in \Cref{subsec:prior_choice}. In the extension of \Cref{subsec:volatility}, the prior on the weights and biases of the volatility network is $\N(0, \sigma_{\mathrm{vol}}^2)$, which pulls the network toward constant variances, as in the baseline model, and we choose $\sigma_{\mathrm{vol}}$ by cross-validation as well.

The other prior standard deviations are fixed in advance, at values that are loose on the scale of the standardized data. The prior standard deviation is 2 for the unconstrained parameters $\bfW_{\text{raw}}$ of the positive weights \eqref{eq:pos_weight} and for the parameters $\alpha_{ij}$ of the off-diagonal entries of $\bfA$, and the prior means of the latter are zero. Since the positive weights and the sign-restricted entries of $\bfA$ are the exponentials of these parameters, a change of one standard deviation already multiplies or divides them by more than seven. The prior on the degrees of freedom of each shock is also weak, and it is centered at 10.

Besides the prior, the size of the networks also limits how flexible the estimated functions can be. Each transformation is an endpoint logit with two hidden layers of 16 $\tanh$ units. The conditioner, whose weights and activation are not restricted, has two hidden layers of 8 units with a smooth activation, the sigmoid linear unit (SiLU), ${x/(1+e^{-x})}$, and the volatility network of \Cref{subsec:volatility} has the same size. Since the size of a network and the strength of its prior play a similar role, it is enough to choose one of them with the data, and we fix the sizes in advance. This follows the usual recommendation to use networks that are large enough to capture the nonlinearities in the data and to control their flexibility through regularization, whose strength can be chosen by cross-validation \citep[Section~11.5.4]{hastie2009}. For the transformations, moreover, relatively small networks are enough, since each of them is an increasing function of a single variable. With other data, the score that we use to choose $\sigma$ (\Cref{subsec:prior_choice}) can also be used to compare networks of different sizes.

Finally, we minimize \eqref{eq:map_objective} with the Adam optimizer \citep{kingma2015} on random mini-batches of the data. \Cref{alg:map} in \Cref{app:algorithms} gives the details of the optimization, including the starting values.

\subsection{Choosing the strength of the prior on the conditioner}\label{subsec:prior_choice}

The choice of $\sigma$ involves a trade-off. With a loose prior, the transformations can change with the state to fit noise in the sample, which worsens the fit on new data, while a tight prior keeps the transformations almost the same in every state and misses state dependence that the data support. The fit on data that were not used in the estimation reflects both problems, so we choose $\sigma$ by cross-validation, as is common for ridge penalties.

More precisely, we use four-fold cross-validation (\Cref{alg:cv}). We split the periods of the sample at random into four groups of equal size, and for each value of $\sigma$ on the grid $\{0.05, 0.1, 0.25, 0.5, 1, 2, 4\}$ we estimate the model four times, leaving out one group each time, and compute the negative log-likelihood of the group left out. The score of $\sigma$ is the negative log-likelihood per observation over the four groups left out, and we estimate the model on the full sample with the value of $\sigma$ that has the lowest score. When several values score within 0.001 of the lowest, the data cannot distinguish between them, and we choose the largest, because a tighter prior could smooth away features of the state that only a few periods support.

For the volatility extension, we choose the prior standard deviation $\sigma_{\mathrm{vol}}$ of the volatility network by the same procedure, after $\sigma$ and with $\sigma$ held at its selected value, on the grid $\{0.1, 0.25, 0.5, 1, 2, 4\}$.

\subsection{Uncertainty: a moving-block bootstrap}\label{subsec:bootstrap}

We measure the uncertainty around the responses with a moving-block bootstrap \citep{kunsch1989}. In linear SVARs identified with sign restrictions, uncertainty bands usually come from Bayesian posterior simulation \citep{uhlig2005, rubio2010}, but in our model the posterior has no closed form, and simulating it over the many weights of the networks would be costly. The bootstrap instead estimates the model again on many samples drawn from the data. Each sample joins blocks of consecutive periods, in which every observation keeps its own state, so that the dependence over time that the model may not capture is preserved within the blocks. Our use of this bootstrap follows \citet{goncalves2004}, who show that it is valid for quasi-maximum likelihood estimators of nonlinear dynamic models.

In the application, we draw 199 samples with blocks of 25 periods, and on each of them we compute the MAP estimate \eqref{eq:map_objective} with $\sigma$ and $\sigma_{\mathrm{vol}}$ held at the values chosen on the original data. The 90\% band of a response is centered on the estimate from the original data, and its width is the distance between the 5th and the 95th percentiles of the bootstrap estimates. \Cref{app:alg_bootstrap} gives the details.

\section{Monte Carlo Experiments}\label{sec:montecarlo}

Before applying the method to real data, we test it on simulated economies whose true responses are known. The experiments that we consider address two questions. The first is whether our method can recover responses that change with the state, the sign and the size of the shock. For that, we consider two artificial economies. In the first one, the interest rate cannot fall below zero, so when the rate is close to this bound, monetary policy can no longer offset the shocks that lower inflation. In the second one, the economy moves gradually between a low-inflation and a high-inflation state, and supply shocks have larger and more persistent effects when inflation is high. The second question is what happens when the truth is linear. With a third, linear economy, we check whether our method imposes nonlinearities that are not in the data, and how much precision it loses against a linear SVAR.

After describing the design of the experiments, we present the three economies, and \Cref{subsec:mc_shocks} shows that the model also recovers the shocks. The last two subsections extend the analysis. \Cref{subsec:mc_volatility} tests the extension of \Cref{subsec:volatility} on a variant of the two-state economy in which the variances of the shocks change with the state, and \Cref{subsec:mc_sample_size} repeats the three experiments with shorter samples.

\subsection{Design}\label{subsec:mc_design}

For each economy, we simulate 100 datasets and estimate the model once on each of them. We summarize the 100 estimates of each response by their median and by the range between their 5th and 95th percentiles (the \emph{spread across datasets}).

Each dataset has 5,000 observations, about the size of the panel of data that we use in \Cref{sec:application}, and the state is the first lag of the variables in each economy. We follow the estimation protocol of \Cref{sec:uncertainty}.\footnote{To save computing time, we choose the prior standard deviation $\sigma$ of the conditioner by cross-validation on the first dataset of each economy, and we use the selected value for the other 99 datasets. Repeating the cross-validation on every dataset would add 28 estimations per dataset.}

We compare the estimated impulse responses with the true ones. We consider the responses on impact to shocks of $\pm1$, $\pm2$ and $\pm3$ standard deviations, and the generalized impulse responses \eqref{eq:girf_def} over 20 periods to shocks of $\pm1$ and $\pm2$ standard deviations. We compute the generalized responses as averages over 64 simulated paths of the future shocks (\Cref{alg:irf}).\footnote{We use the same random draws for the true and for the estimated responses, so that simulation noise does not affect the comparison.}

We evaluate the estimates with two measures. The first is the error of the estimated responses at a point of evaluation,
\[
    \frac{\sum_k \bigl|\hat\psi_k - \psi_k\bigr|}{\sum_k |\psi_k|},
\]
where $\hat\psi_k$ and $\psi_k$ are the estimated and the true responses, and the sums run over all the responses that we consider. We compute this error on impact and over periods 1 to 19 after the shock. We report the average of this error over the 100 estimates (the \emph{typical error}) and the error of the median estimate. The second measure is a set of ratios of responses that capture the nonlinear features of each economy, such as the response of inflation to a negative demand shock relative to its response to a positive one, and that equal one in a linear model.

\subsection{Experiment 1: a lower bound on the interest rate}\label{subsec:mc_zlb}

The zero lower bound on the interest rate is a well-known case in which the transmission of shocks depends on the state of the economy \citep{eggertsson2003}. Away from the bound, the central bank moves the policy rate in response to demand shocks, which partly offsets their effect on inflation. Near the bound, it can still raise the rate after a positive demand shock, but it cannot cut it much further after a negative one. A negative demand shock therefore lowers inflation by more than a positive shock of the same size raises it.

To reproduce this feature, we simulate a model where inflation ($\pi_t$) and the nominal interest rate ($i_t$) are driven by a demand shock ($\eta_1$) and a monetary policy shock ($\eta_2$). The shocks enter through the indices $\bfz_t = \bfA\bfeta_t$, with
\[
    \bfA_{\text{true}} = \begin{pmatrix} 1.0 & -0.7 \\ 0.5 & 1.0 \end{pmatrix},
\]
so a positive demand shock raises inflation and the rate, and a contractionary policy shock raises the rate and lowers inflation. The interest rate follows a Taylor rule with a lower bound at zero,
\begin{equation}\label{eq:zlb_rate}
    i_t = \text{softplus}_\beta\!\left(\mu_i(1-\rho_i) + \rho_i\, i_{t-1} + \phi_{i\pi}\, \pi_{t-1} + z_{2,t}\right),
\end{equation}
where $\text{softplus}_\beta(x) = \beta\log(1+e^{x/\beta})$ is a smooth and strictly increasing approximation to $\max(x, 0)$. Inflation is
\begin{equation}\label{eq:zlb_infl}
    \pi_t = \rho_\pi\, \pi_{t-1} + \phi_{\text{lag},i}\,(i_{t-1} - \mu_i) + \tilde\sigma(z_{1,t},\, i_{t-1}) \cdot z_{1,t},
\end{equation}
where the scale of the surprise to inflation, $z_{1,t}$, depends on its sign and on the interest rate of the previous period:
\begin{equation}\label{eq:zlb_vol}
    \tilde\sigma(z_1,\, i_{t-1}) = \begin{cases} \sigma_0 & \text{if } z_1 \geq 0, \\ \sigma_0\!\left(1 + \kappa\cdot\text{sigmoid}\!\left(-\gamma\,(i_{t-1} - \bar\imath)\right)\right) & \text{if } z_1 < 0. \end{cases}
\end{equation}
When the lagged rate is well above the threshold $\bar\imath$, negative surprises have the same scale $\sigma_0$ as positive ones. As the rate falls below the threshold, their scale rises toward $\sigma_0(1+\kappa)$, because monetary policy can no longer offset them. We set $\sigma_0 = 0.4$, $\kappa = 1.5$, $\gamma = 5$ and $\bar\imath = 0.5$ in the scale, and $\beta = 0.2$, $\mu_i = 0.8$, $\rho_\pi = 0.85$, $\rho_i = 0.2$, $\phi_{i\pi} = 0.2$ and $\phi_{\text{lag},i} = -0.4$ in the two equations. The shocks follow a Student-$t$ distribution with 5 degrees of freedom, scaled to unit variance.

In both equations, the variable is an increasing function of its own index in every state, as the model requires. The function of inflation has a kink at zero, which the networks approximate with a smooth function. The lower bound is itself smooth: with $\beta = 0.2$, it differs from a hard bound by at most 0.14, when the rate without the bound would be exactly zero, against a steady-state rate of 0.8.

The economy has two nonlinear features. First, the interest rate responds less to the shocks that push it down than to those that push it up, and the effect of the former is less than proportional to their size, because the rate cannot fall below zero. Second, the shocks that lower inflation have larger effects than those that raise it, and the difference grows as the rate approaches the bound. We evaluate the responses at two points, the steady state, with inflation at zero and the rate at $\mu_i = 0.8$, and a point near the bound, with inflation at zero and the rate at 0.1.

\begin{figure}[htbp]
\centering
\includegraphics[width=\textwidth]{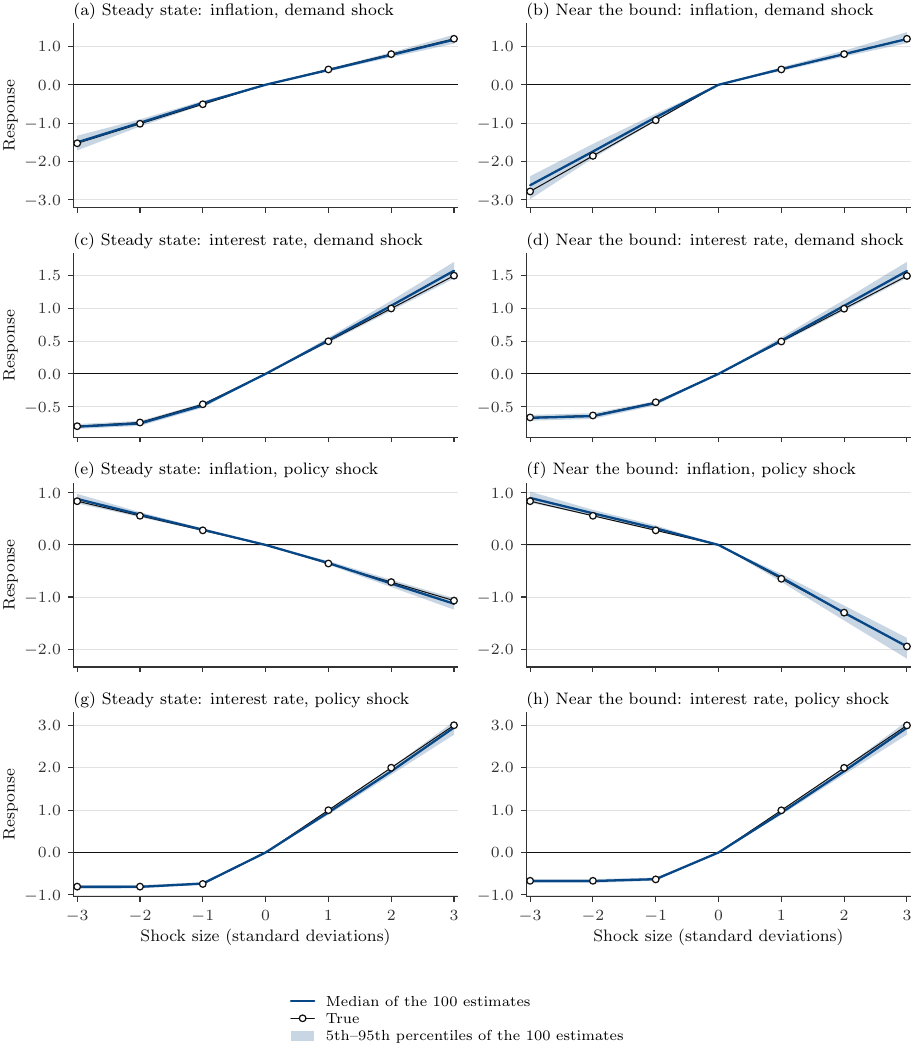}
\caption{Lower bound: impact responses by size of the shock}\label{fig:mc_zlb_impact}
\vspace{0.3em}
{\footnotesize Notes: Left column: at the steady state. Right column: near the bound. Median (solid line) and 5th--95th percentiles (shaded) of the 100 estimates. Black line with circles: true response, computed at $\pm1$, $\pm2$ and $\pm3$ standard deviations.}
\end{figure}

Cross-validation selects $\sigma = 0.5$ in this economy. \Cref{fig:mc_zlb_impact} shows the estimated responses on impact as functions of the size of the shock, at the steady state (left column) and near the bound (right column). The median estimates are close to the true responses at both points. They follow the steeper response of inflation to negative demand shocks near the bound (panel b), and they reproduce the lower bound on the policy rate, which limits how much the rate can fall (panels c, d, g and h).

\begin{figure}[htbp]
\centering
\includegraphics[width=\textwidth]{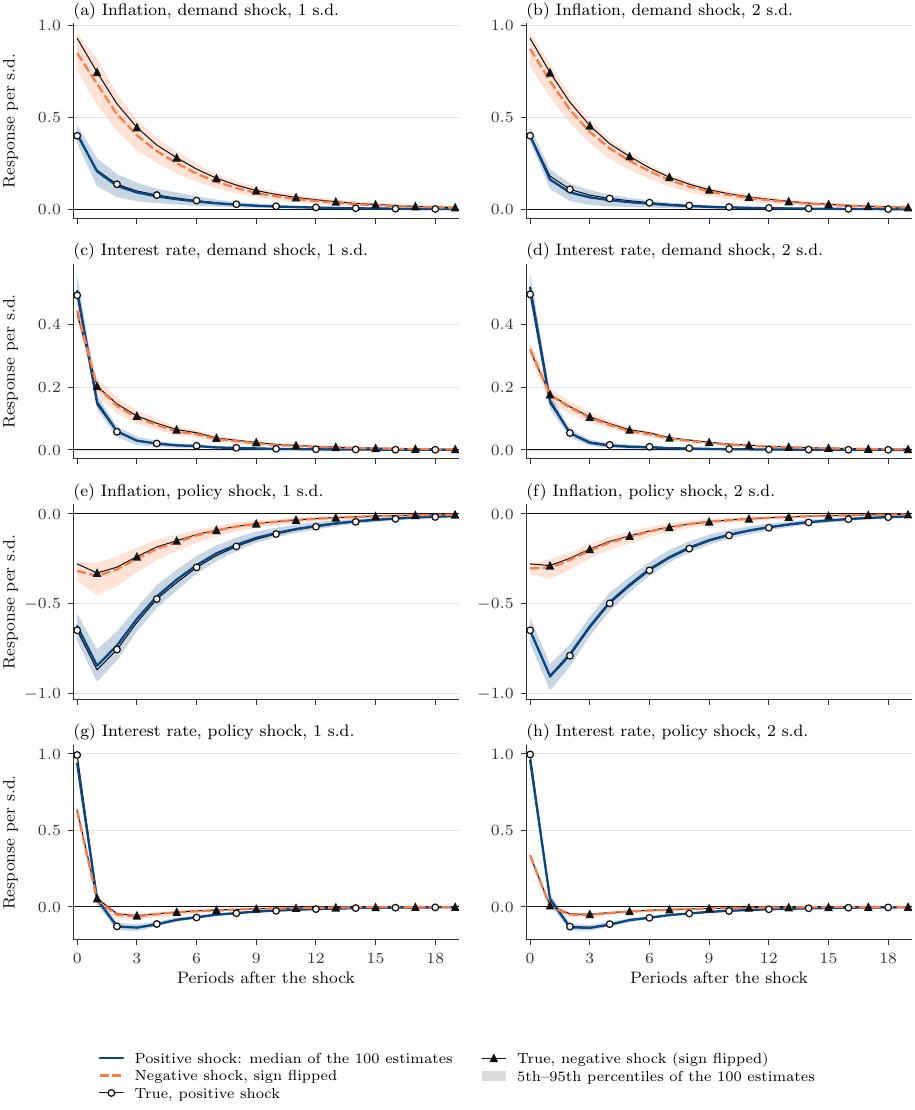}
\caption{Lower bound: generalized impulse responses near the bound}\label{fig:mc_zlb_dynamic}
\vspace{0.3em}
{\footnotesize Notes: Shocks of one standard deviation (left column) and two standard deviations (right column), each response divided by the size of the shock. Solid blue line: positive shock. Dashed orange line: negative shock, with its sign flipped. Median and 5th--95th percentiles of the 100 estimates. Black lines with markers: true responses (open circles for the positive shock, filled triangles for the negative one).}
\end{figure}

The estimates also follow the true responses over time, as \Cref{fig:mc_zlb_dynamic} shows near the bound for shocks of one and two standard deviations. We divide each response by the size of the shock, so a response that is proportional to the size looks the same in both columns. The median estimates capture the asymmetry in the response of inflation, which falls by more after negative demand shocks and contractionary policy shocks than it rises after shocks of the opposite sign (panels a, b, e and f). They also capture the effect of the bound on the interest rate, whose response per standard deviation is smaller when a larger shock pushes it down (panels c, d, g and h).

\begin{table}[htbp]
\centering
\small
\caption{Lower bound: true and estimated ratios of impact responses to shocks of two standard deviations}\label{tab:mc_ratios_zlb}
\begin{tabular}{lccc}
\toprule
Ratio & Truth & Median & Spread \\
\midrule
(a) Inflation after demand, $|{-2}|/|{+2}|$, steady state & 1.27 & 1.29 & 1.13--1.45 \\
(a) Inflation after demand, $|{-2}|/|{+2}|$, near the bound & 2.32 & 2.16 & 1.89--2.50 \\
(b) Inflation after $-2$ demand, near the bound / steady state & 1.82 & 1.75 & 1.51--2.01 \\
(c) Rate after policy, $|{-2}|/|{+2}|$, steady state & 0.40 & 0.42 & 0.39--0.45 \\
(c) Rate after policy, $|{-2}|/|{+2}|$, near the bound & 0.33 & 0.35 & 0.32--0.38 \\
\bottomrule
\end{tabular}
\par\smallskip
{\footnotesize Notes: Median and Spread: median and 5th--95th percentiles of the estimates across 100 datasets.}
\end{table}

\Cref{tab:mc_ratios_zlb} summarizes these features with ratios of responses on impact. The median estimates are close to the true values of the five ratios of this economy. The largest difference is in the asymmetry of inflation near the bound (ratio a), 2.16 in the median estimate against 2.32 in the truth.

Quite importantly, these results are obtained without telling the model that the interest rate has a lower bound. \citet{mavroeidis2021} and \citet{aruoba2022} build the bound into a structural VAR, which requires a censored likelihood and an estimation procedure designed for this constraint, and any other nonlinearity would have to be specified separately. In our method, the bound is one more nonlinearity in the transformation of the interest rate, and the networks learn it from the data in the same way as the other nonlinear features of this economy.

\subsection{Experiment 2: a two-state economy}\label{subsec:mc_two_state}

Several recent papers argue that inflation reacts more strongly to economic conditions when the labor market is tight or when inflation is already high \citep{benigno2023s, hardinglindetrabandt2023}. The second experiment builds this feature into a simple economy with two states. We assume that inflation is moderately persistent and responds little to output in the low-inflation state, and that it is more persistent and responds more in the high-inflation state. The weight on the high-inflation state rises gradually with inflation in the previous period, so a shock that moves inflation also changes how the economy responds in the following periods.

We simulate output growth ($x_t$) and inflation ($\pi_t$), driven by a demand shock ($\eta_1$) and a supply shock ($\eta_2$). The process is a smooth-transition VAR of the type used by \citet{auerbach2012}:
\begin{align}
    x_t &= c_x + b_{xx}\, x_{t-1} + b_{x\pi}\, \pi_{t-1} + \sigma_x\, z_{1,t}, \label{eq:ts_output}\\
    \pi_t &= c_\pi(F_t) + \kappa(F_t)\, x_{t-1} + \rho(F_t)\, \pi_{t-1} + \sigma_\pi(F_t)\, z_{2,t}, \label{eq:ts_inflation}
\end{align}
where $\bfz_t = \bfA\bfeta_t$, each state-dependent coefficient is a weighted average of its values in the two states, $m(F_t) = (1-F_t)\, m_L + F_t\, m_H$, and the weight on the high-inflation state is
\begin{equation}\label{eq:ts_weight}
    F_t = \frac{1}{1+\exp\!\big(-\gamma\,(\pi_{t-1}-\bar\pi)\big)}.
\end{equation}
We set the sharpness to $\gamma = 1$ and the threshold to $\bar\pi = 3.2$, so that the weight on the high-inflation state exceeds one half in about half of the periods and the sample is about equally informative on the two states. The two states differ only in the inflation equation. In the high-inflation state, inflation is more persistent ($\rho_H = 0.9$ against $\rho_L = 0.6$), responds more to output growth ($\kappa_H = 0.2$ against $\kappa_L = 0.05$) and has larger surprises ($\sigma_{\pi,H} = 1.4$ against $\sigma_{\pi,L} = 0.7$), and the intercepts place inflation at 2 if the economy stays in the low-inflation state and at 6 if it stays in the high-inflation state. The true matrix is
\[
    \bfA_{\text{true}} = \begin{pmatrix} 1.0 & -0.5 \\ 0.3 & 1.0 \end{pmatrix},
\]
so a positive demand shock raises output growth and inflation, and a positive (adverse) supply shock lowers output growth and raises inflation. The shocks follow the same distribution as in the lower-bound economy, and \Cref{app:mc_calibration} reports the remaining parameters. We evaluate the responses at the two points where the economy would settle if it stayed in one state, with inflation at 2 and at 6.

\begin{figure}[htbp]
\centering
\includegraphics[width=0.85\textwidth]{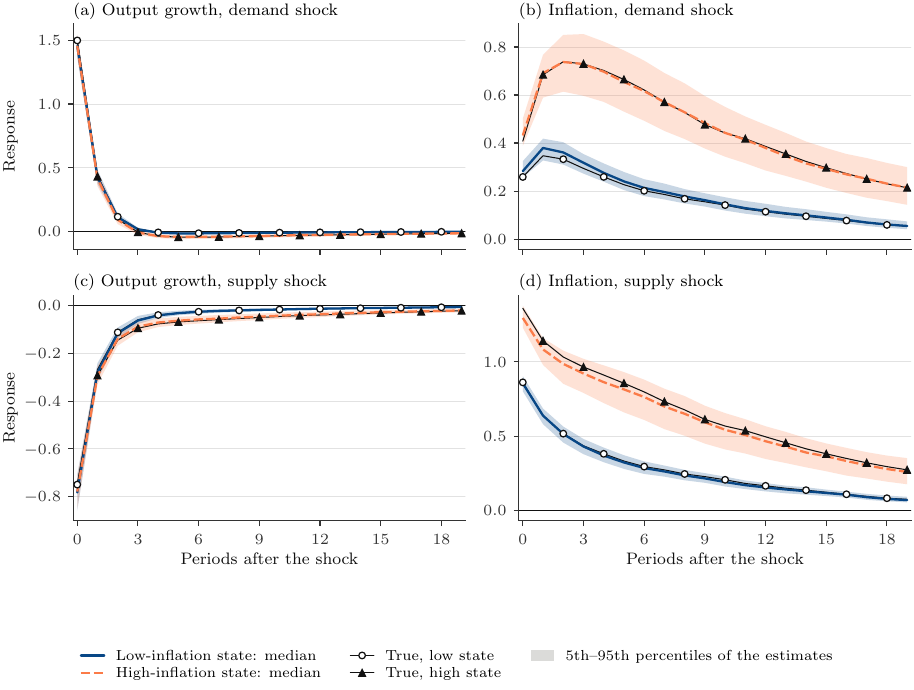}
\caption{Two-state economy: generalized impulse responses to a positive shock of one standard deviation}\label{fig:mc_ts_states1}
\vspace{0.3em}
{\footnotesize Notes: Solid blue line: low-inflation state. Dashed orange line: high-inflation state. Median and 5th--95th percentiles of the estimates across datasets. Black lines with markers: true responses (open circles for the low state, filled triangles for the high state).}
\end{figure}

\begin{figure}[htbp]
\centering
\includegraphics[width=0.85\textwidth]{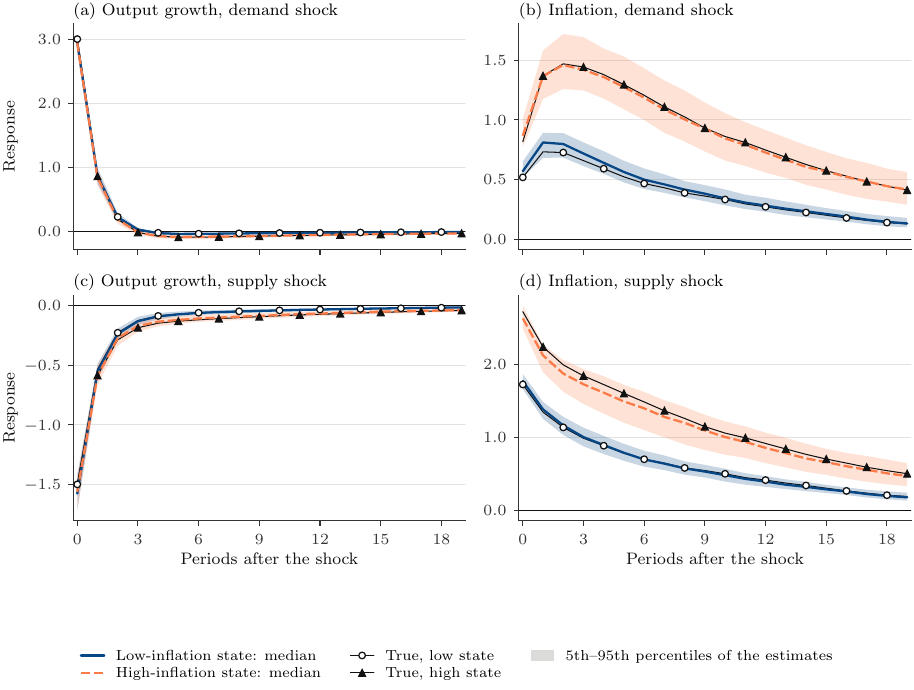}
\caption{Two-state economy: generalized impulse responses to a positive shock of two standard deviations}\label{fig:mc_ts_states2}
\vspace{0.3em}
{\footnotesize Notes: Solid blue line: low-inflation state. Dashed orange line: high-inflation state. Median and 5th--95th percentiles of the estimates across datasets. Black lines with markers: true responses (open circles for the low state, filled triangles for the high state).}
\end{figure}

In this economy, cross-validation selects $\sigma = 0.25$. The estimates recover the difference between the states, as \Cref{fig:mc_ts_states1} shows for positive shocks of one standard deviation. The median estimates follow the larger and more persistent responses of inflation in the high-inflation state, after both supply and demand shocks (panels b and d), and, as in the truth, they show almost no difference between the states in the responses of output growth (panels a and c).

\begin{table}[htbp]
\centering
\small
\caption{Two-state economy: true and estimated ratios of the responses of inflation to supply shocks}\label{tab:mc_ratios_ts}
\begin{tabular}{lccc}
\toprule
Ratio & Truth & Median & Spread \\
\midrule
(a) Impact of $+1$, high / low state & 1.58 & 1.51 & 1.40--1.61 \\
(b) 12-period sum after $+1$, high / low state & 2.22 & 2.16 & 1.77--2.54 \\
(c) 12-period sum in the low state, $+2$ / $-2$ & 1.55 & 1.56 & 1.36--1.75 \\
\bottomrule
\end{tabular}
\par\smallskip
{\footnotesize Notes: Median and Spread: median and 5th--95th percentiles of the estimates across 100 datasets.}
\end{table}

The results are similar for shocks of two standard deviations (\Cref{fig:mc_ts_states2}). The only visible difference is in the response of inflation to a demand shock in the low-inflation state, where the median estimate lies slightly above the truth in the first periods (panel b).

We summarize how the effects of supply shocks on inflation depend on the state with three different ratios (\Cref{tab:mc_ratios_ts}). The first two compare the high-inflation and the low-inflation states, on impact (ratio a) and for the cumulative response over 12 periods (ratio b), which also reflects the higher persistence of inflation in the high state. The third compares the 12-period sums after positive and negative shocks of two standard deviations in the low-inflation state (ratio c), and it is above one because a positive supply shock pushes the economy toward the high-inflation state. The median estimates of the ratios capture most of the difference between the states, both on impact (1.51 against 1.58 in the truth) and over 12 periods (2.16 against 2.22), and they reproduce the asymmetry between positive and negative supply shocks in the low-inflation state (1.56 against 1.55). \Cref{app:mc_bands} compares the responses to positive and negative shocks of one standard deviation in both states.

As with the lower bound, these results are obtained without telling the model that the economy has two states. A smooth-transition VAR such as that of \citet{auerbach2012} requires the researcher to choose the number of states, the variable that drives the transition between them and the form of the transition function. In our method, the conditioner receives the lags of both variables, and it learns from the data how the transformations, and with them the responses, change with lagged inflation.

\subsection{Experiment 3: a linear economy}\label{subsec:mc_linear}

When the true data generating process is linear, the flexibility of the model can have two costs. Its many parameters can make the estimates noisier than those of a linear SVAR, and one could think that it would find asymmetries or state dependence that are not in the data. Thus, the third economy that we simulate and evaluate is the two-state economy kept in its high-inflation state in every period. It is a VAR(1) with fixed coefficients,
\[
    \bfy_t = \bfc_H + \mathbf{B}_H\, \bfy_{t-1} + \bfD_H\, \bfA\, \bfeta_t, \qquad
    \mathbf{B}_H = \begin{pmatrix} 0.3 & -0.05 \\ 0.2 & 0.9 \end{pmatrix}, \qquad
    \bfD_H = \begin{pmatrix} 1.5 & 0 \\ 0 & 1.4 \end{pmatrix},
\]
with the same $\bfA$ and the same distribution of the shocks as in the two-state economy. The responses do not depend on the state, and since the model is linear, every response is proportional to the size of the shock. We evaluate the responses at the resting point of the economy, where it would settle without shocks, and at a high-inflation point, with inflation one standard deviation higher. %

\begin{table}[htbp]
\centering
\small
\caption{Linear economy: estimated ratios of responses, all equal to one in the truth}\label{tab:mc_ratios_linear}
\begin{tabular}{lcc}
\toprule
Ratio & Median & Spread \\
\midrule
Supply, impact of $-2$ / $+2$ & 1.01 & 1.00--1.03 \\
Supply, 12-period sum of $+2$ / twice $+1$ & 1.01 & 1.00--1.03 \\
Supply, 12-period sum of $+1$, high-inflation / resting point & 1.02 & 0.98--1.07 \\
Demand, impact of $-2$ / $+2$ & 1.00 & 1.00--1.01 \\
Demand, 12-period sum of $+2$ / twice $+1$ & 1.02 & 1.00--1.02 \\
Demand, 12-period sum of $+1$, high-inflation / resting point & 1.03 & 0.98--1.08 \\
\bottomrule
\end{tabular}
\par\smallskip
{\footnotesize Notes: Median and Spread: median and 5th--95th percentiles of the estimates across 100 datasets.}
\end{table}

To measure the first cost, we also estimate on the same datasets a linear SVAR(1) with independent Student-$t$ shocks by maximum likelihood. This benchmark identifies $\bfA$ in the same way as our method, through the non-Gaussian distribution of the shocks and the sign restrictions, so the comparison isolates the cost of the flexible transformations. To measure the second cost, we use six ratios of responses, which all equal one in this economy, since the responses are symmetric, proportional to the size of the shock and the same at the two points of evaluation (\Cref{tab:mc_ratios_linear}). Cross-validation selects $\sigma = 0.05$, the tightest value on the grid, as we would expect when nothing in the data changes with the state.

\begin{figure}[htbp]
\centering
\includegraphics[width=0.85\textwidth]{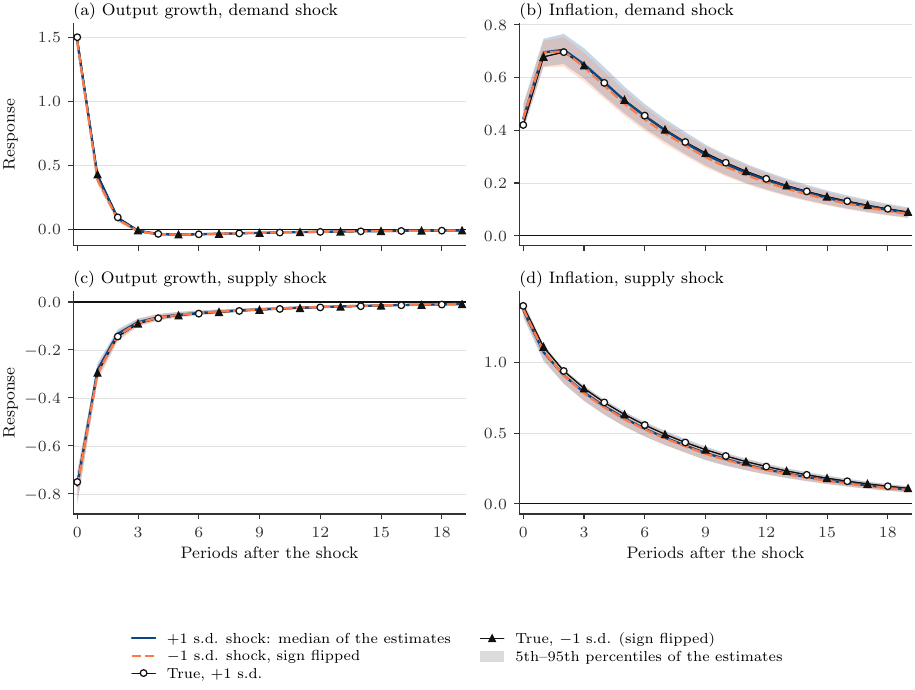}
\caption{Linear economy: generalized impulse responses at the resting point}\label{fig:mc_linear}
\vspace{0.3em}
{\footnotesize Notes: Shocks of $\pm1$ standard deviation. Solid blue line: positive shock. Dashed orange line: negative shock, with its sign flipped. Median and 5th--95th percentiles of the estimates across datasets. Black lines with markers: true responses (open circles for the positive shock, filled triangles for the negative one).}
\end{figure}
Both costs are small. The typical error of our model is between 3.1\% and 3.3\% on impact, against 2.4\% for the linear SVAR, and between 6.5\% and 7.1\% over periods 1 to 19, against 4.9\%. At the same time, the model finds little nonlinearity that is not in the data. The median estimate of every ratio in \Cref{tab:mc_ratios_linear} is between 1.00 and 1.03, and in \Cref{fig:mc_linear} the median responses to positive and negative shocks of one standard deviation are almost identical to each other and to the true responses.

Across the three economies, a single estimate is typically 3\% to 5\% away from the true responses on impact and 6.5\% to 10.5\% away over periods 1 to 19, while the median of the 100 estimates is 2\% to 3.5\% and 3\% to 5\% away, so over periods 1 to 19 most of the error of a single estimate comes from sampling variation. With smaller or larger networks, these errors change by less than two percentage points (\Cref{app:mc_size}).

\subsection{Estimated shocks}\label{subsec:mc_shocks}

\begin{figure}[!htb]
\centering
\includegraphics[width=\textwidth]{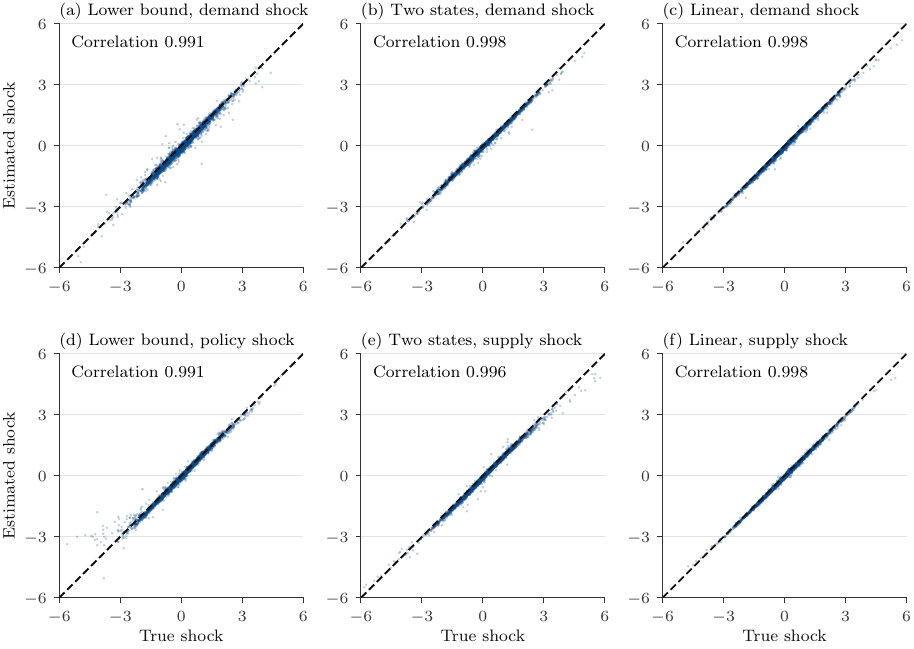}
\caption{Estimated against true shocks}\label{fig:mc_shocks}
\vspace{0.3em}
{\footnotesize Notes: One dataset of each economy: the dataset whose correlation, averaged over the two shocks, is the median of the 100 datasets. Top row: demand shocks. Bottom row: policy shocks (lower bound) and supply shocks (two states, linear). The dashed line is the 45-degree line.}
\end{figure}

Besides the responses, it is also important to check if the model can recover the structural shocks themselves. \Cref{fig:mc_shocks} plots the estimated against the true shocks in one dataset of each economy, the one with the median correlation between the two. The points lie close to the 45-degree line for both shocks in all three economies, and the correlations are 0.99 or higher.

\subsection{An economy with state-dependent shock variances}\label{subsec:mc_volatility}

With a fourth economy, we test the volatility network of \Cref{subsec:volatility}. It is a variant of the two-state economy of \Cref{subsec:mc_two_state}, in which the variances of the shocks move with the state,
\[
    \Var(\bfeta_t \mid \bfc_t) = (1-F_t)\, \mathbf{V}_L + F_t\, \mathbf{V}_H, \qquad \mathbf{V}_L = \diag(2,\, 0.5), \qquad \mathbf{V}_H = \diag(0.5,\, 2).
\]
The demand shock is therefore the larger one in the low-inflation state, and the supply shock is the larger one in the high-inflation state: from the first to the second, the standard deviation of the demand shock halves and that of the supply shock doubles. On each of 100 datasets from this economy, we estimate both the baseline model, in which the variances are constant, and the model with the volatility network. %

\begin{figure}[htbp]
\centering
\includegraphics[width=0.85\textwidth]{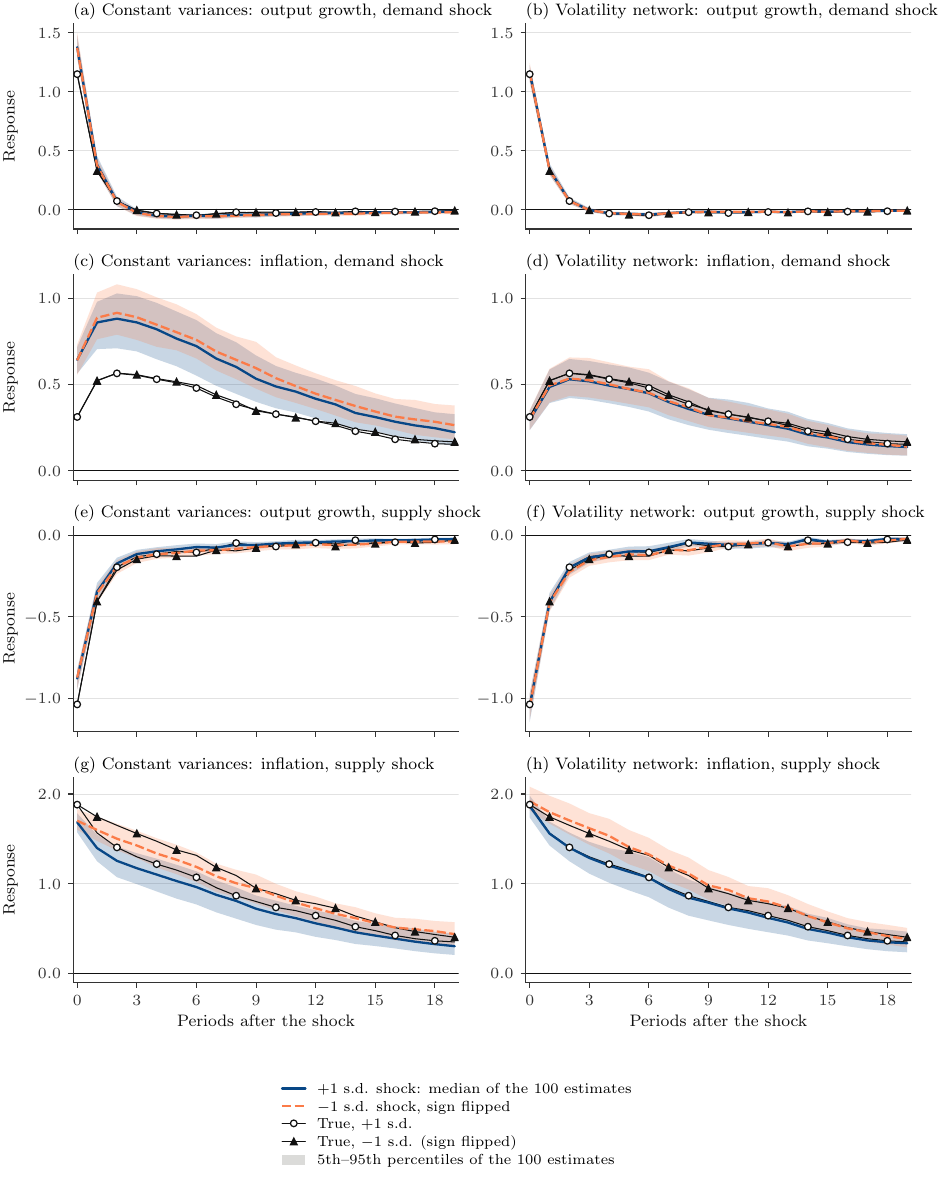}
\caption{Economy with state-dependent shock variances: generalized impulse responses in the high-inflation state}\label{fig:mc_vol}
\vspace{0.3em}
{\footnotesize Notes: Shocks of $\pm1$ standard deviation. Left column: the model with constant shock variances. Right column: the model with the volatility network. Solid blue line: positive shock. Dashed orange line: negative shock, with its sign flipped. Median and 5th--95th percentiles of the 100 estimates. Black lines with markers: true responses (open circles for the positive shock, filled triangles for the negative one).}
\end{figure}

This economy lies outside the baseline model. In that model, the state changes the responses only through the slope of the transformations, which is common to all the shocks, so the effect of one shock cannot grow while that of the other shrinks. Estimated without the volatility network, the model therefore overstates the effects of the demand shock in the high-inflation state, where that shock is smaller than average, and understates those of the supply shock on impact (\Cref{fig:mc_vol}, left column). The response of inflation to a positive demand shock, for example, peaks at 0.88 in the median estimate, against 0.56 in the truth. With the volatility network, the estimates follow the true responses (right column). The typical error on impact falls from 19.7\% to 3.7\% in the low-inflation state and from 21.0\% to 4.1\% in the high-inflation state, and the error in periods 1 to 19 falls from 13.6\% to 9.0\% and from 23.8\% to 10.0\%. These errors are close to those of the two-state economy with constant variances.

\begin{figure}[htbp]
\centering
\includegraphics[width=\textwidth]{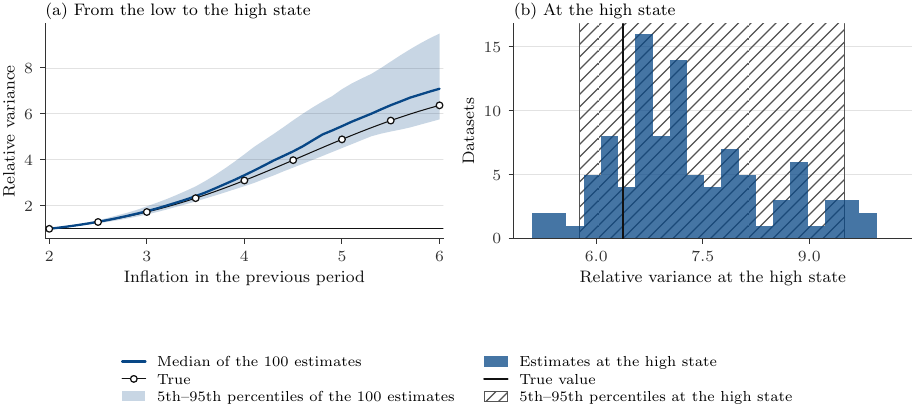}
\caption{Economy with state-dependent shock variances: relative variance of the shocks}\label{fig:mc_vol_var}
\vspace{0.3em}
{\footnotesize Notes: Variance of the supply shock relative to the demand shock in the model with the volatility network, set to one at the low-inflation state, along the line from the low-inflation to the high-inflation state. Panel (a): median and 5th--95th percentiles of the 100 estimates, and the truth. Panel (b): the 100 estimates at the high-inflation state, their 5th--95th percentiles (hatched) and the true value.}
\end{figure}

The network also recovers the variances. Since the data only identify the variance of one shock relative to the other, and only relative to a reference state (\Cref{subsec:volatility}), \Cref{fig:mc_vol_var} shows the variance of the supply shock relative to that of the demand shock, set to one in the low-inflation state. In the truth, this relative variance rises to 6.4 in the high-inflation state. The estimates reproduce the shape of the increase, and their median in the high-inflation state is 7.1, with a spread across datasets from 5.8 to 9.5.

Moreover, the extension costs little when it is not needed. We also estimate the model with the volatility network on the three economies of the previous subsections, in which the variances are constant. In many of the datasets the network switches off, and in the others it finds only small changes in the variances. The responses hardly change, and their errors differ from those of the baseline model by at most 0.3 percentage points.

\subsection{Shorter samples}\label{subsec:mc_sample_size}

Finally, a researcher who works with the data of a single country typically has between 500 and 800 monthly observations, far fewer than the 5,000 of the experiments above. We therefore repeat the three experiments with 500 and with 1,000 observations, again with 100 datasets of each length, and we keep the estimation protocol unchanged. %

As we would expect, the errors become larger when the sample is shorter (\Cref{tab:mc_sample_size}, top panel). With 500 observations, the typical error in periods 1 to 19 is between 22\% and 34\%, around three times as large as with 5,000 observations. This is close to the factor of $\sqrt{10} \approx 3.2$ by which the standard deviation of a parametric estimator grows when the sample is ten times smaller, so the flexible model loses precision at about the same rate as a parametric one. Even with 500 observations, the true responses lie inside the spread across datasets in almost every period.

\begin{table}[htbp]
\centering
\small
\caption{Shorter samples: errors of the responses and nonlinear features}\label{tab:mc_sample_size}
\setlength{\tabcolsep}{3.8pt}
\begin{tabular}{lcccc}
\toprule
 & & \multicolumn{3}{c}{Observations} \\
\cmidrule(lr){3-5}
 & Truth & 500 & 1,000 & 5,000 \\
\midrule
\multicolumn{5}{l}{\textit{Errors in periods 1--19 (\%), typical / median}} \\
Lower bound, steady state & & 27.5 / 11.6 & 19.1 / 7.4 & 10.5 / 4.6 \\
Lower bound, near the bound & & 34.3 / 25.9 & 22.5 / 14.9 & 10.5 / 5.1 \\
Two states, low inflation & & 26.8 / 14.5 & 28.5 / 14.7 & 8.9 / 4.1 \\
Two states, high inflation & & 27.5 / 14.4 & 27.5 / 17.2 & 8.4 / 2.9 \\
Linear, resting point & & 22.3 / 14.1 & 16.1 / 12.0 & 6.5 / 4.2 \\
Linear, high inflation & & 22.9 / 10.2 & 15.5 / 6.9 & 7.1 / 3.4 \\
\midrule
\multicolumn{5}{l}{\textit{Ratios of responses: median (spread)}} \\
Lower bound (a), steady state & 1.27 & 1.50 (1.14--2.16) & 1.47 (1.20--1.74) & 1.29 (1.13--1.45) \\
Lower bound (a), near the bound & 2.32 & 1.75 (1.15--2.38) & 1.99 (1.47--2.40) & 2.16 (1.89--2.50) \\
Lower bound (b) & 1.82 & 1.23 (1.07--1.67) & 1.52 (1.25--1.82) & 1.75 (1.51--2.01) \\
Two states (a) & 1.58 & 1.40 (1.13--1.92) & 1.35 (1.22--1.52) & 1.51 (1.40--1.61) \\
Two states (b) & 2.22 & 2.23 (1.20--3.92) & 2.45 (1.78--3.25) & 2.16 (1.77--2.54) \\
Two states (c) & 1.55 & 1.79 (1.26--2.67) & 1.55 (1.28--1.84) & 1.56 (1.36--1.75) \\
Linear: range of six medians & 1 & 1.00--1.04 & 1.00--1.07 & 1.00--1.03 \\
\bottomrule
\end{tabular}
\par\smallskip
{\footnotesize Notes: 100 datasets per economy and length. Typical: the average error of a single estimate. Median: the error of the median estimate across datasets. The ratios are defined in \Cref{tab:mc_ratios_zlb,tab:mc_ratios_ts,tab:mc_ratios_linear}, which also report the values for 5,000 observations; spread: 5th--95th percentiles of the 100 estimates. A few estimates per economy and length are left out of the responses over time, because their simulated paths leave the range of the data.}
\end{table}

\begin{figure}[htbp]
\centering
\includegraphics[width=\textwidth]{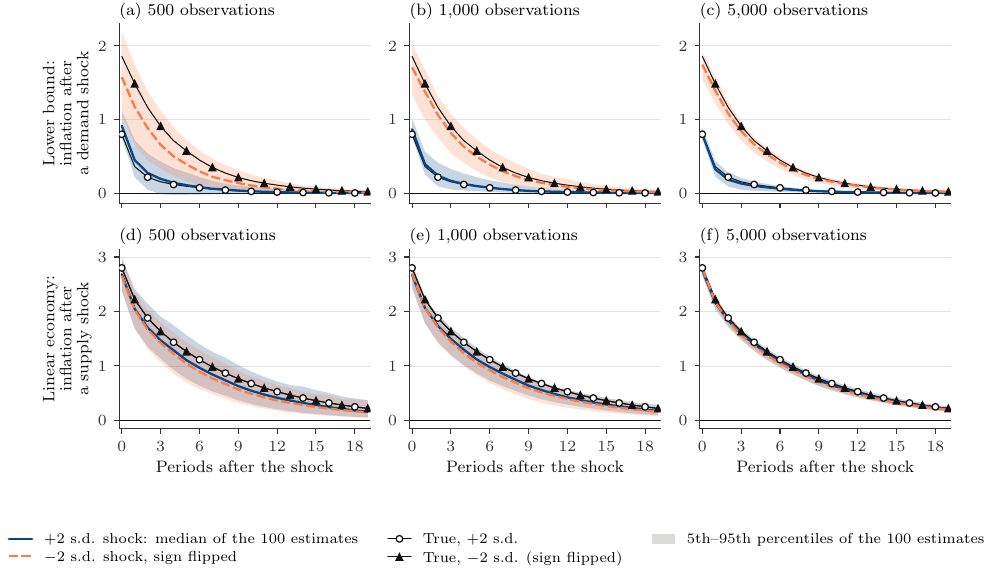}
\caption{Shorter samples: generalized impulse responses to shocks of $\pm2$ standard deviations}\label{fig:mc_sample_size}
\vspace{0.3em}
{\footnotesize Notes: Top row: lower-bound economy, response of inflation to a demand shock near the bound. Bottom row: linear economy, response of inflation to a supply shock at the resting point. Columns: datasets of 500, 1,000 and 5,000 observations. Solid blue line: positive shock. Dashed orange line: negative shock, with its sign flipped. Median and 5th--95th percentiles of the 100 estimates. Black lines with markers: true responses (open circles for the positive shock, filled triangles for the negative one).}
\end{figure}

The error of the median estimate also increases, so part of the additional error is common to all datasets. The ratios in the bottom panel of \Cref{tab:mc_sample_size} show that this common error has a clear direction: with fewer observations, the estimated responses differ less between the states than the true ones. In the lower-bound economy, for example, a negative demand shock of two standard deviations lowers inflation 1.82 times as much near the bound as in the steady state (ratio b), and the median estimate of this ratio is 1.23 with 500 observations, 1.52 with 1,000 and 1.75 with 5,000. Even with 500 observations, however, the method finds that negative demand shocks have larger effects near the bound in nearly every dataset, since the spread of ratio b lies above one, and \Cref{fig:mc_sample_size} shows how the estimated response approaches the true one as the sample grows (top row). In the two-state economy, the estimates also find the larger effect of supply shocks in the high-inflation state. On impact they understate it, with a median ratio of 1.40 with 500 observations and 1.35 with 1,000, against 1.58 in the truth (ratio a), while over 12 periods the median ratio is close to the truth or slightly above it (ratio b).

These results reflect the role of the prior. At its center, the transformations are the same in every state (\Cref{subsec:map}), and with fewer observations the data pull the estimate less strongly away from it, so the estimated responses move toward responses that do not depend on the state. In short samples, the prior therefore makes the method conservative. It finds little nonlinearity that is not in the data, since in the linear economy the median estimates of the six ratios are between 1.00 and 1.07 with the shorter samples and the responses to positive and negative shocks are almost identical (\Cref{fig:mc_sample_size}, bottom row). When the responses do change with the state, the method finds the direction of the change and tends to understate its size.

The application of \Cref{sec:application} therefore pools the data of nine countries, which gives about as many observations as the samples of the previous subsections, and with samples of this size the method recovers the differences between the states closely. Such samples are now available in many applications, since monthly data for panels of countries, regions or sectors often cover several decades.
\section{Application: Demand, Supply and Monetary Policy Shocks in Nine Economies}\label{sec:application}

We now apply our method to a monthly panel of nine advanced economies. In this application we consider three variables, industrial production growth, inflation and a short-term interest rate, together with three shocks identified with sign restrictions: a demand shock, a supply shock and a monetary policy shock. We estimate the model with the estimation protocol of \Cref{sec:uncertainty}, and we ask whether the effects of the shocks are nonlinear in their size or sign and whether they depend on the state of the economy. We also ask whether the variances of the shocks change with the state, using the volatility network of \Cref{subsec:volatility}.

\subsection{Data and specification}\label{subsec:app_identification}\label{subsec:data_panel}

As \Cref{subsec:mc_sample_size} shows, the method needs long samples to recover how the responses change with the state, so we pool the data of several countries. Our panel contains monthly data for Canada, France, Germany, Italy, Japan, the Netherlands, Spain, the United Kingdom and the United States from January 1973 to December 2025. Each country enters the sample when its data start, which gives a total of 5,075 country-months, about as many as in the simulated experiments.\footnote{\Cref{app:data_sources} lists the sources and the sample of each country.} Since monthly changes in industrial production (IP) and consumer prices are noisy, we use three-month log changes, $100\times(\log X_t - \log X_{t-3})$, while the interest rate enters in levels, in percent.

We estimate a single model for the nine countries, in which the matrix $\bfA$ and the distributions of the shocks are common to all of them, and the differences between countries come from eight country dummies, with the United States as the reference country. In most linear panel VARs, country dummies only allow the intercepts to differ, while the dynamics are the same in every country, an assumption that \citet{canova2013} argue is difficult to justify. In our model, the dummies are part of the state $\bfc_t$ and therefore inputs to the conditioner, so they can change the shape of each country's transformations and the way these transformations depend on the past, while adding only a few parameters to the model. Hence, the responses of a country can differ from those of the United States both in their size and in their nonlinearities. %

Besides the country dummies, the state contains 12 lags of each of the three variables, which we enter as moving averages, that is, for each variable and each $\ell = 1, \ldots, 12$, the average of its last $\ell$ values. \citet{gouletcoulombe2021} propose these moving averages, which they call MARX, and show that shrinking the coefficients of the averages toward zero amounts to shrinking the coefficients of consecutive lags toward each other, as in the smoothness priors of \citet{shiller1973}. The prior on our conditioner, which is centered at zero, works in the same way, whereas with the lags themselves as inputs it would shrink the effect of each lag toward zero on its own. Since each average divides by the number of lags that it contains, it also shrinks the effects of distant lags more strongly toward zero, as the Minnesota prior does in Bayesian VARs \citep{litterman1986}.\footnote{The first layer of the conditioner combines its inputs linearly. If it gives the weight $w_\ell$ to the average of the last $\ell$ values of a variable, the implied weight on lag $k$ of that variable is $b_k = \sum_{\ell=k}^{12} w_\ell/\ell$. Hence $b_k - b_{k+1} = w_k/k$ and $b_{12} = w_{12}/12$, and with independent priors $w_\ell \sim \N(0, \sigma^2)$ the prior variance of $b_k$, $\sigma^2 \sum_{\ell=k}^{12} \ell^{-2}$, falls with $k$.} The state also contains one dummy for each month of 2020, which allows the transformations to take a different shape during the pandemic. %

Since $\bfA$ is common, the shocks are identified with the same restrictions in all countries, namely the signs of their effects on impact listed in \Cref{tab:app_signs}. A demand shock raises IP, inflation and the interest rate. An adverse supply shock lowers IP and raises inflation, and we leave its effect on the interest rate unrestricted, since a central bank that faces higher inflation and lower activity at the same time can move the rate in either direction. A monetary policy tightening, finally, raises the interest rate and lowers IP and inflation. The restrictions on IP and inflation follow the logic of \citet{canova2002}, who separate supply, demand and monetary disturbances in the G-7 economies by the signs of the comovements of output, inflation and real balances.

\begin{table}[htbp]
\centering
\caption{Sign restrictions on the effects on impact}\label{tab:app_signs}
\begin{tabular}{lccc}
\toprule
 & Demand & Supply & Monetary policy \\
\midrule
IP growth & $+$ & $-$ & $-$ \\
Inflation & $+$ & $+$ & $-$ \\
Short-term interest rate & $+$ & free & $+$ \\
\bottomrule
\end{tabular}
\end{table}

Finally, our cross-validation procedure selects $\sigma = 0.25$ for the prior on the conditioner (\Cref{subsec:prior_choice}), and the estimated degrees of freedom of the Student-$t$ distributions are 15.3, 15.4 and 14.7 for the demand, supply and monetary policy shocks. The model also includes the volatility network of \Cref{subsec:volatility}, which takes the lags as its input, and we discuss the choice of its prior at the end of \Cref{subsec:real_results}.

\subsection{Estimated impulse response functions}\label{subsec:real_results}

We compute the generalized impulse responses \eqref{eq:vol_girf} over the first 12 months after the shock and from two different states. The first is the average state, in which all lags are at their sample means. The second is the state of June 2022. Over the 12 months to June 2022, US inflation was on average 1.3 standard deviations above its mean and the short rate 1.2 standard deviations below it, and the rate stayed below 0.4\% until February, rising quickly after the Federal Reserve started to raise its policy rate in March. This state therefore combines a year of high inflation with an interest rate that had just left its lower bound.

\begin{figure}[htbp]
\centering
\includegraphics[width=0.85\textwidth]{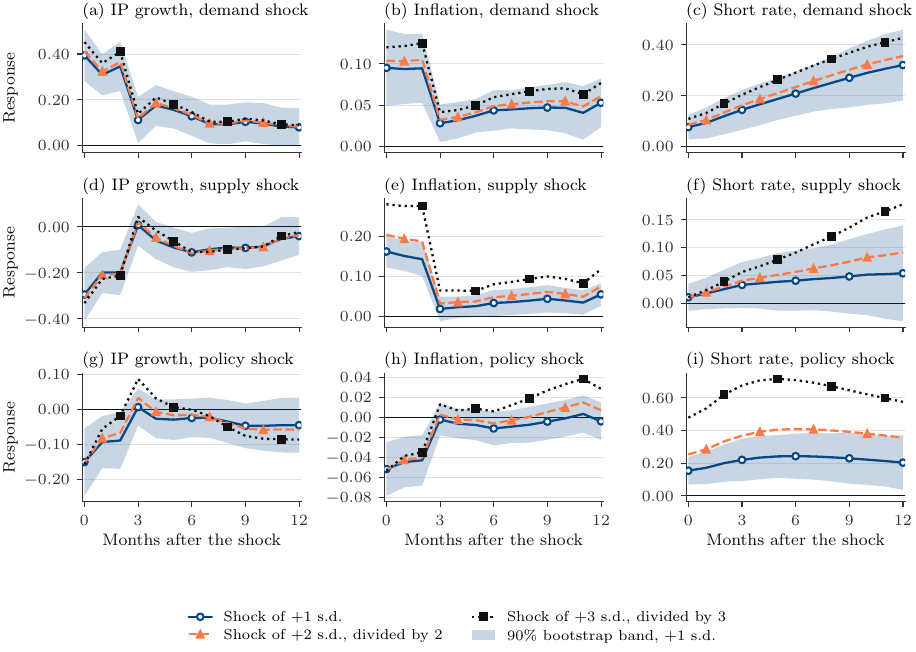}
\caption{Responses from the average state to positive shocks of different sizes}\label{fig:app_sizes}
\vspace{0.3em}
{\footnotesize Notes: Responses of the United States to shocks of $+1$, $+2$ and $+3$ standard deviations, each divided by the size of its shock. Solid line with circles: $+1$. Dashed line with triangles: $+2$. Dotted line with squares: $+3$. Shaded area: 90\% band of the response to $+1$.}
\end{figure}

\Cref{fig:app_sizes} shows the responses from the average state in the reference country (the United States) to positive shocks of one, two and three standard deviations, each divided by the size of its shock, so that the three lines coincide when a response is proportional to the size of the shock. The responses to demand shocks are close to linear. A demand shock of one standard deviation raises IP growth by 0.39 and inflation by 0.10 percentage points on impact, and the short rate then rises gradually, to 0.32 percentage points after a year, as it would under a central bank that responds to activity and inflation (\Cref{fig:app_sizes}, panels a to c). After larger shocks, the responses grow only slightly more than proportionally but stay within the band of the response to one standard deviation throughout the year.

Supply shocks have a more nonlinear effect on inflation. An adverse supply shock of one standard deviation lowers IP growth by 0.30 and raises inflation by 0.16 percentage points on impact, while the short rate hardly moves and its band includes zero over the whole year (panels d to f). Larger adverse shocks raise inflation more than proportionally. Per standard deviation of the shock, a shock of three standard deviations raises inflation by 0.28 percentage points on impact, and inflation stays above the band of the response to one standard deviation for the whole year (panel e). The short rate then also rises more than proportionally in the second half of the year (panel f), as a central bank would do in response to the larger rise in inflation, while IP growth responds close to proportionally.

The clearest nonlinearity is in the response of the short rate to monetary policy shocks. A tightening of one standard deviation raises the rate by 0.15 percentage points on impact, after which the rate keeps rising for six months, to 0.24 percentage points, and is still 0.20 percentage points higher after a year. On impact, IP growth falls by 0.15 and inflation by 0.05 percentage points (panels g to i). After larger tightenings, the responses of IP growth and inflation on impact grow in proportion to the size of the shock, while that of the rate grows more than proportionally. Per standard deviation of the shock, a tightening of three standard deviations raises the rate by 0.48 percentage points on impact, 3.1 times the response to a tightening of one standard deviation, with a 90\% band for this ratio from 1.95 to 4.25, and the rate is still 0.71 percentage points higher after six months, against 0.24 (panel i).

\Cref{fig:app_sizes_neg} in \Cref{app:negative_shocks} shows the responses to negative shocks, each divided by the size of its shock and with its sign flipped, so that they can be compared directly with the responses to positive shocks in \Cref{fig:app_sizes}. For shocks of one standard deviation, the two are close to mirror images, within 6\% of each other on impact. With larger shocks, the main difference is in the short rate. A large easing also lowers the rate more than proportionally, but much less than a large tightening raises it. Per standard deviation of the shock, an easing of three standard deviations lowers the rate by 0.25 percentage points on impact and by 0.41 after six months, against 0.48 and 0.71 after a tightening of the same size, and the gap persists over the whole year. Inflation also responds asymmetrically. A large favorable supply shock lowers inflation more than proportionally in the first three months, but by less than a large adverse shock raises it, 0.23 against 0.28 percentage points per standard deviation on impact, although the 90\% band of this difference includes zero. Similarly, inflation rises slightly more after a large increase in demand than it falls after a large decrease. The only other difference is in IP growth, which falls more than proportionally in the first three months after a large fall in demand.

Two mechanisms in the literature can give rise to these nonlinearities in the response of inflation. The first is state-dependent pricing. More firms change their prices after large shocks, so large shocks pass through to prices more than proportionally in the first months \citep{cavallo2024, blanco2024}, and with positive trend inflation, menu costs make prices adjust upward more readily than downward \citep{ballmankiw1994}. The second is a Phillips curve that is flat when inflationary pressures are subdued and steepens when they are elevated, as in \citet{hardinglindetrabandt2023}, so that large increases in costs or in demand raise inflation by more than decreases of the same size lower it. Monetary policy shocks move inflation too little for these nonlinearities to appear: a tightening of three standard deviations lowers inflation on impact by about as much as an adverse supply shock of one standard deviation raises it.

\begin{figure}[htbp]
\centering
\includegraphics[width=0.85\textwidth]{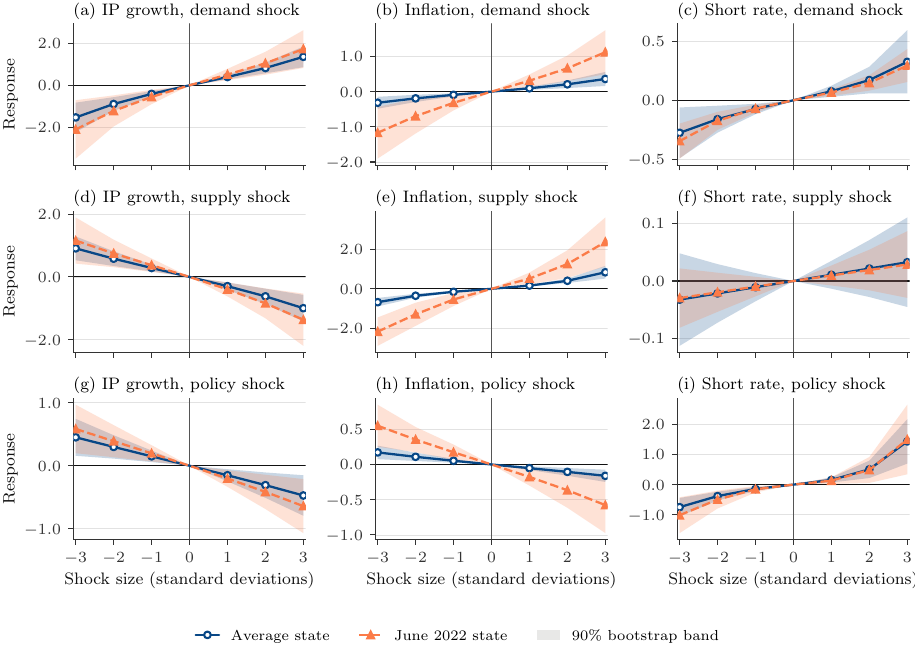}
\caption{Responses on impact to shocks of different sizes, average state and June 2022 state}\label{fig:app_impact}
\vspace{0.3em}
{\footnotesize Notes: Responses of the United States in the month of the shock. Solid line with circles: the average state. Dashed line with triangles: the June 2022 state. Shaded areas: 90\% bands.}
\end{figure}

\begin{figure}[htbp]
\centering
\includegraphics[width=0.85\textwidth]{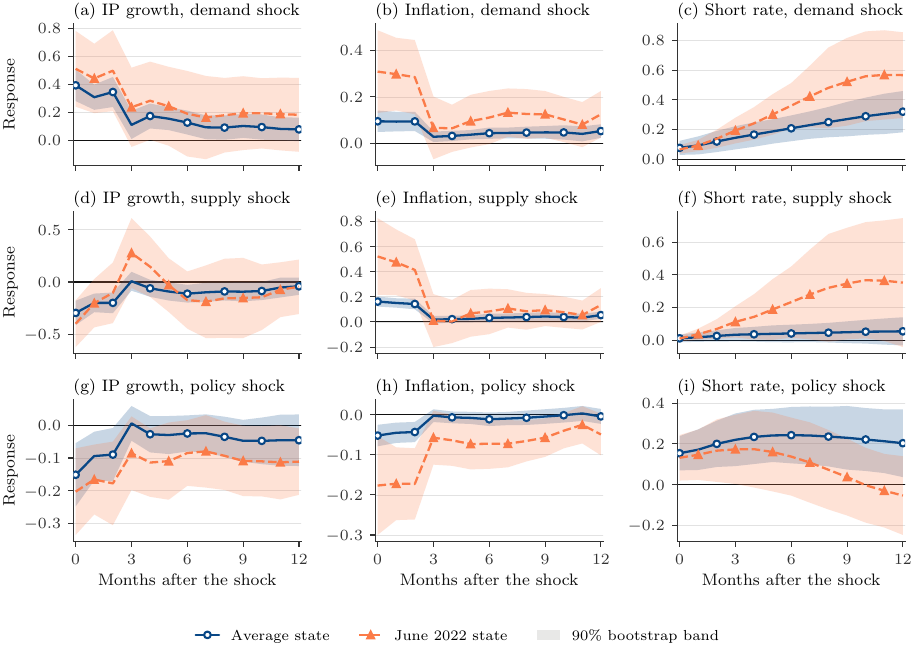}
\caption{Responses to shocks of one standard deviation, average state and June 2022 state}\label{fig:app_june2022}
\vspace{0.3em}
{\footnotesize Notes: Responses of the United States to a shock of $+1$ standard deviation. Solid line with circles: the average state. Dashed line with triangles: the June 2022 state. Shaded areas: 90\% bands.}
\end{figure}

\Cref{fig:app_impact} compares the responses on impact from the average state and from the June 2022 state, for shocks between $-3$ and $+3$ standard deviations, and \Cref{fig:app_june2022} compares the dynamic responses over the year to shocks of one standard deviation. From the June 2022 state, inflation responds much more strongly to every shock. On impact, its response is 3.2 to 3.6 times as large as from the average state, for each of the three shocks and for positive and negative shocks of one standard deviation. Moreover, \Cref{fig:app_june2022} shows that the larger response of inflation is also more persistent in general. After a demand shock, for example, inflation stays between 0.10 and 0.13 percentage points higher from month 5 to month 10, against about 0.04 from the average state. Finally, the responses of IP growth on impact are about 1.3 times as large as from the average state, but the 90\% bands of these ratios include one.

The two mechanisms discussed above also imply that inflation should respond more strongly when it has recently been high. With state-dependent pricing, firms change their prices more often when inflation is high, so shocks pass through to prices faster \citep{nakamura2018, blanco2024}. During the recent surge, the frequency of price changes rose sharply with inflation, as this channel predicts, in the United States \citep{montag2025} and in the euro area \citep{gautier2026}. With a nonlinear Phillips curve, inflation becomes more sensitive to activity and costs when the economy runs hot \citep{benigno2023s, hardinglindetrabandt2023}. Our estimates are consistent with both explanations, since the model measures how the transmission changes with the state without identifying the mechanism behind the change. %

From the June 2022 state, a monetary policy tightening raises the US rate by almost as much as from the average state but lowers inflation by much more. A tightening of one standard deviation raises the rate by 0.13 percentage points on impact, against 0.15 from the average state, and lowers inflation by 0.18 percentage points, against 0.05 (\Cref{fig:app_impact}, panels h and i). Inflation then stays 0.06 to 0.07 percentage points lower from month 3 to month 9, against about 0.01 from the average state, even though the rise in the rate is gone after ten months (\Cref{fig:app_june2022}, panels h and i). This result is also in line with \citet{ascarihaber2022}, who find for the United States that the price level responds more strongly to monetary policy shocks when trend inflation is high, as state-dependent pricing predicts.

In addition, the responses of the US rate to demand and supply shocks change with the state. From the June 2022 state, the rate rises by 0.57 and 0.35 percentage points after 12 months, against 0.32 and 0.05 from the average state (\Cref{fig:app_june2022}, panels c and f), consistent with a central bank that responds to the larger and more persistent rise in inflation after these shocks (panels b and e).

The June 2022 state also follows a year close to the lower bound. Apart from the United States, where the rate had been rising quickly since March 2022, the rate responds less than from the average state in most countries. Averaged over all nine countries, each from its own June 2022 state, a tightening of one standard deviation raises the rate by 0.07 percentage points on impact and an easing lowers it by 0.08, against 0.15 in both directions when each country starts from its average state. For both the tightening and the easing, the response from June 2022 is smaller than the response from the average state in 92\% of the bootstrap estimates. The bound therefore compresses the responses of the rate in both directions. %

\begin{figure}[htbp]
\centering
\includegraphics[width=0.85\textwidth]{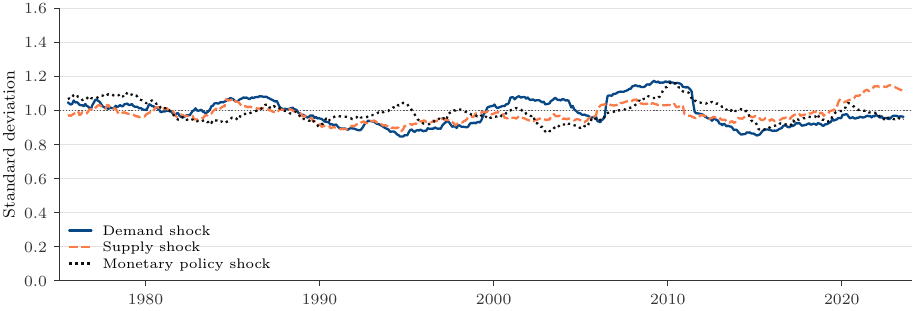}
\caption{Volatility of the estimated shocks}\label{fig:app_shock_volatility}
\vspace{0.3em}
{\footnotesize Notes: Standard deviations of the estimated shocks in centered five-year windows, all countries pooled and 2020 left out.}
\end{figure}

Finally, the model lets the data choose between two explanations for the large changes in the volatility of the data over the sample: shocks whose variances change with the state, through the volatility network of \Cref{subsec:volatility}, or shocks of constant variance whose transmission changes with the state. Cross-validation selects the smallest value on the grid for the prior on the volatility network, $\sigma_{\mathrm{vol}} = 0.1$, at which the variances of the shocks barely change, so the data prefer the second explanation. Consistent with this, \Cref{fig:app_shock_volatility} shows that the standard deviations of the estimated shocks stay between 0.85 and 1.17 over the whole sample, including around the global financial crisis, when IP growth became much more volatile, and after the pandemic, when inflation did. This result differs from much of the literature on VARs with time-varying parameters or regime switching, which attributes such changes mainly to the variances of the shocks \citep{primiceri2005, sims2006}. However, in our model a common change in the slopes of the transformations can play part of that role, so the result means that, once the transmission of the shocks depends on the state, the data do not call for shocks whose variances also change.

\section{Conclusion}\label{sec:conclusion}

Linear SVARs identified with sign restrictions assume that the effects of a shock are proportional to its size, symmetric in its sign and the same in every state of the economy, and most nonlinear alternatives relax one of these assumptions by imposing a particular form, such as two regimes, a threshold or an occasionally binding constraint, that the researcher chooses in advance. This paper has proposed a structural nonlinear VAR, the Structural Monotonic Flow, that relaxes all three assumptions without choosing the form of the nonlinearity, while sign restrictions still provide the economic identification of the shocks.

To do so, we model each observed variable as an unknown function of one linear combination of independent, non-Gaussian shocks, and we let neural networks learn the shape of each function and how it changes with the state. We impose only one restriction on these shapes, namely that each function is increasing. This restriction keeps the signs of the effects on impact equal to those of the structural matrix for every shock size and in every state, and it also makes the model invertible, so that it has an exact likelihood. Since the priors are centered on a linear model in which the state plays no role, and cross-validation chooses how far the data can move the estimates away from it, the estimated responses become nonlinear only where the data support it. In three simulated economies, one with a lower bound on the interest rate, one with two inflation states and one with linear dynamics, the method recovers the true responses with typical errors of 3\% to 5\% on impact, and when the truth is linear it finds little nonlinearity that is not in the data.

Since a flexible model of this kind needs long samples, the application pools nine advanced economies, and the responses of the United States show nonlinearities in all three dimensions. A large monetary tightening raises the interest rate more than proportionally and by much more than a large easing lowers it. After a year of high inflation, as in mid-2022, inflation responds on impact more than three times as strongly to shocks as from the average state, and theory offers several mechanisms for this pattern, among them state-dependent pricing and a nonlinear Phillips curve. The data also prefer this state-dependent transmission to shocks whose variance changes with the state, since cross-validation switches the volatility network off and the large changes in the volatility of the data come through the transformations and the dynamics. One implication is that estimates of transmission drawn mostly from calmer periods understate how strongly inflation responds to shocks after a period of high inflation.

The main restriction of the method is the single-index structure, which keeps the sign restrictions global: each observed variable responds to the shocks of a period through one linear combination of them (\Cref{subsec:why_index}). Letting the shocks interact more freely would require a multivariate map that keeps the sign restrictions for every shock size and every state and keeps the shocks identified, which general nonlinear mixtures do not \citep{hyvarinen1999}, and we leave this extension to future research.

\bibliographystyle{apalike}
\bibliography{references}

\clearpage
\appendix
\crefalias{section}{appendix}      %
\crefalias{subsection}{appendix}

\section{Estimation and Simulation Algorithms}\label{app:algorithms}

This appendix describes the four computations behind the estimates and the responses of the paper. \Cref{alg:map} computes the MAP estimate of \Cref{subsec:map} for a given prior. \Cref{alg:cv} chooses the prior standard deviation of the conditioner, as described in \Cref{subsec:prior_choice}, by applying \Cref{alg:map} to parts of the sample. \Cref{alg:irf} computes the generalized impulse responses \eqref{eq:girf_def} of an estimated model by simulation, and \Cref{alg:bootstrap} repeats the estimation and the computation of the responses on resampled data to obtain the uncertainty bands of \Cref{subsec:bootstrap}. The Monte Carlo experiments of \Cref{sec:montecarlo} use the first three algorithms, and the application of \Cref{sec:application} uses all four.

\subsection{The MAP estimate}\label{app:alg_map}

\Cref{alg:map} computes the MAP estimate \eqref{eq:map_objective} for given prior means and prior standard deviations. The objective depends on thousands of parameters, and its minimum has no closed form, so we minimize it numerically by stochastic gradient descent. At each step, the algorithm evaluates the objective on a random subset of the observations, the mini-batch, and moves the parameters a small distance in the direction that lowers it. We use the Adam optimizer \citep{kingma2015}, which scales the step of each parameter by a running estimate of the size of its gradients, so that parameters whose gradients differ greatly in size, such as the weights of the networks and the entries of $\bfA$, move at comparable speeds.

\begin{algorithm}[H]
\caption{MAP estimate (\Cref{subsec:map})}\label{alg:map}
\begin{algorithmic}[1]
\Require Data $\{(\bfy_t, \bfc_t)\}_{t=1}^{T}$, prior means $\Theta^*$ and standard deviations $\sigma_k$, steps $S = 20{,}000$, mini-batch size $n = 2{,}048$, initial learning rate $0.002$
\State Standardize each variable to mean zero and unit variance (country by country in a panel)
\State Start the transformation and conditioner parameters at $\Theta^*$, every sign-restricted off-diagonal entry of $\bfA$ at a magnitude of $e^{-0.5}\approx 0.61$ and every unrestricted entry at zero
\For{$s = 1$ to $S$}
    \State Draw a mini-batch $\mathcal{I}_s$ of $n$ periods from $\{1,\ldots,T\}$ at random, with replacement
    \State $\LL \leftarrow -\frac{1}{n}\sum_{t \in \mathcal{I}_s} \log p(\bfy_t \mid \bfc_t, \Theta) + \frac{1}{T}\sum_k \frac{(\Theta_k - \Theta^*_k)^2}{2\sigma_k^2}$ \Comment{\eqref{eq:full_loglik} and \eqref{eq:map_objective}}
    \State Update $\Theta$ with one Adam step on $\nabla_\Theta \LL$, with the norm of the gradient clipped at 1 and the learning rate following a cosine schedule
\EndFor
\State \Return $\hat\Theta$
\end{algorithmic}
\end{algorithm}

The first two lines prepare the estimation. We standardize each variable, country by country in a panel, so that the prior applies on the same scale to every variable. The parameters of the transformations and of the conditioner start at their prior means, so the optimizer starts from the center of the prior. We compute these prior means once for the architecture of the paper, by choosing the parameters of the transformations so that each of them equals the identity on $[-8, 8]$, which contains almost all the standardized observations, and by setting the weights of the conditioner on the state to zero, which makes the transformations the same in every state. Outside this interval, the transformations remain close to the identity. The off-diagonal entries of $\bfA$ start at values that we fix in advance, so that every estimation in the paper starts from the same point, and the zero start of the unrestricted entries favors neither sign.

The loop then takes $S$ steps. At each step, the loss $\LL$ is the objective \eqref{eq:map_objective} divided by $T$, with the average log-likelihood over the sample replaced by its average over the mini-batch. Since the average over a random mini-batch is an unbiased estimate of the average over the sample, each step moves the parameters, on average, in the direction that lowers the objective. When the sample has fewer than $n$ observations, as in the shorter samples of \Cref{subsec:mc_sample_size}, every step uses the whole sample. The learning rate, which sets the size of the steps, starts at 0.002 and falls along a cosine curve to $10^{-5}$ at the last step, so that the steps are large at the beginning, when the parameters are far from the minimum, and small at the end, when the estimate settles. The algorithm returns the parameters of the last step.

\subsection{Cross-validation of the prior on the conditioner}\label{app:alg_cv}

\Cref{alg:cv} chooses the prior standard deviation $\sigma$ of the conditioner, which governs how much the transformations can change with the state (\Cref{subsec:prior_choice}). It measures how well the model estimated with each value of $\sigma$ predicts data that the estimation did not use. The algorithm splits the periods of the sample at random into four groups of equal size, and for each value on the grid it estimates the model four times with \Cref{alg:map}, each time on three of the groups, and scores the estimate by the negative log-likelihood of the group left out. Since every period is left out exactly once, the score of $\sigma$ is the negative log-likelihood per observation over the whole sample, in which each observation is evaluated at an estimate that did not use it. Leaving out random periods is valid although the data are time series, because the likelihood of each observation conditions on its own lags through the state $\bfc_t$, provided that the model leaves no serial correlation in the shocks \citep{bergmeir2018}. In a panel, each group contains whole periods, the same for every unit, so that the shocks common to several units are not divided between groups.

\begin{algorithm}[H]
\caption{Choice of the conditioner prior by four-fold cross-validation (\Cref{subsec:prior_choice})}\label{alg:cv}
\begin{algorithmic}[1]
\Require Standardized data $\{(\bfy_t, \bfc_t)\}_{t=1}^{T}$, grid $\mathcal{S}$ of prior standard deviations, tolerance $\tau = 0.001$
\State Split the periods $\{1, \ldots, T\}$ at random into four groups $\mathcal{G}_1, \ldots, \mathcal{G}_4$ of equal size
\For{each $\sigma \in \mathcal{S}$ and $k = 1, \ldots, 4$}
    \State Compute the MAP estimate $\hat\Theta_{k}(\sigma)$ of \eqref{eq:map_objective} on the periods outside $\mathcal{G}_k$, with prior standard deviation $\sigma$
    \State $\text{NLL}_k(\sigma) \leftarrow -\sum_{t \in \mathcal{G}_k} \log p\big(\bfy_t \mid \bfc_t, \hat\Theta_{k}(\sigma)\big)$
\EndFor
\State $\text{score}(\sigma) \leftarrow \frac{1}{T}\sum_{k=1}^{4} \text{NLL}_k(\sigma)$ for each $\sigma \in \mathcal{S}$
\State $\sigma^* \leftarrow \max\{\sigma \in \mathcal{S} : \text{score}(\sigma) \le \min_{s \in \mathcal{S}} \text{score}(s) + \tau\}$ \Comment{Ties go to the loosest prior}
\State Compute the MAP estimate $\hat\Theta$ on all $T$ periods with $\sigma^*$
\State \Return $\hat\Theta$, $\sigma^*$
\end{algorithmic}
\end{algorithm}

The last lines select the value of $\sigma$ and estimate the model with it. When several values score within $\tau$ of the lowest, the algorithm takes the largest of them, for the reason given in \Cref{subsec:prior_choice}, and it then estimates the model once more on the whole sample with the selected value. With the seven values of the grid, the cross-validation requires 28 estimations. For the volatility extension, the same algorithm, with the same four groups, chooses $\sigma_{\mathrm{vol}}$.

\subsection{Generalized impulse responses}\label{app:alg_irf}

\Cref{alg:irf} computes the generalized impulse response \eqref{eq:girf_def} of an estimated model, the difference between the expected path of the data after a shock of size $\delta$ to shock $j$ and the expected path without it, given the history $\Omega_{t-1}$. These expectations have no closed form, because the future shocks pass through the nonlinear functions $g_i$ and move the state, so we approximate them by averages over $M = 64$ simulated paths of the future shocks. For each path, the algorithm simulates the economy twice from the same history, once with the shock and once without it. At each horizon, it builds the state from the history and the values simulated so far, combines the shocks with $\hat\bfA$ into the indices, and inverts each estimated transformation to obtain the value of each variable. Since each transformation is strictly increasing, the equation $f_{i,\hat\theta}(y;\bfc) = z_i$ has exactly one solution, which bisection finds by repeatedly halving an interval that contains it.

\begin{algorithm}[H]
\caption{Generalized impulse responses (\Cref{subsec:state_dep_irf})}\label{alg:irf}
\begin{algorithmic}[1]
\Require Estimate $\hat\Theta = (\hat\theta, \hat\bfA)$, history $\Omega_{t-1}$, shock $j$, size $\delta$, horizon $H$, $M = 64$ paths of future shocks $\bfeta^{(m)}_{t+1:t+H}$ (32 scrambled Sobol points and their antithetic counterparts, mapped into the estimated Student-$t$ distributions)
\For{$m = 1$ to $M$}
    \For{the shocked path ($\bfeta_t = \delta\bfe_j$) and the baseline path ($\bfeta_t = \mathbf{0}$), with $\bfeta_{t+h} = \bfeta^{(m)}_{t+h}$ for $h \ge 1$}
        \For{$h = 0$ to $H$}
            \State Build the state $\bfc_{t+h}$ from $\Omega_{t-1}$ and the values of the path up to $t+h-1$
            \State $\bfz \leftarrow \hat\bfA\,\bfeta_{t+h}$ \Comment{shocks scaled to the state first with the volatility extension}
            \State For each $i$, find $y_{i,t+h}$ with $f_{i,\hat\theta}(y_{i,t+h};\bfc_{t+h}) = z_i$ by bisection
        \EndFor
    \EndFor
    \State $\mathbf{d}^{(m)}_h \leftarrow \bfy^{\text{shocked}}_{t+h} - \bfy^{\text{baseline}}_{t+h}$ for $h = 0, \ldots, H$
\EndFor
\State $\text{GIRF}_j(h, \delta, \Omega_{t-1}) \leftarrow \frac{1}{M}\sum_{m=1}^{M} \mathbf{d}^{(m)}_h$, converted back to the units of the data
\State \Return the responses
\end{algorithmic}
\end{algorithm}

The future shocks come from 32 scrambled Sobol points \citep{sobol1967, owen1997}, quasi-random numbers that cover the range of the shocks more evenly than independent draws, and from their antithetic counterparts, in which the sign of every shock is reversed, so that the future shocks average exactly zero across the 64 paths. Both sets are mapped into the estimated Student-$t$ distributions of the shocks. Since the shocked and the baseline simulations of each path share the same future shocks, most of the simulation noise cancels in their difference. With the volatility extension, the algorithm multiplies the shocks of each period by their standard deviations in the state that the path has reached, as in \eqref{eq:vol_girf}. The last step converts the responses back to the units of the data by reversing the standardization of \Cref{alg:map}.

In the application, when a simulated path moves so far outside the range of the data that a transformation can no longer be inverted numerically, we drop it together with its antithetic partner and average over the remaining paths.

\subsection{The moving-block bootstrap}\label{app:alg_bootstrap}

\Cref{alg:bootstrap} computes the uncertainty bands of the application (\Cref{subsec:bootstrap}). It draws $B$ new samples from the data, estimates the model on each of them with \Cref{alg:map}, computes the responses of each estimate with \Cref{alg:irf}, and uses the spread of these responses across samples to measure the uncertainty around the responses estimated from the original data. Each new sample, or resample, is made of blocks of $\ell = 25$ consecutive periods, which start at random periods of the original sample and are joined until the resample has $T$ periods. Within each block the data keep their order in time, and every observation keeps its own state $\bfc_t$, computed from the original data.

\begin{algorithm}[H]
\caption{Moving-block bootstrap (\Cref{subsec:bootstrap})}\label{alg:bootstrap}
\begin{algorithmic}[1]
\Require Data $\{(\bfy_t, \bfc_t)\}_{t=1}^{T}$ in original units, $\sigma^*$ and $\sigma_{\mathrm{vol}}^*$ from \Cref{alg:cv}, block length $\ell = 25$, number of resamples $B$
\For{$b = 1$ to $B$}
    \State Draw $\lceil T/\ell \rceil$ starting periods at random from $\{1, \ldots, T - \ell + 1\}$
    \State Join the blocks of $\ell$ consecutive periods that begin at them and keep the first $T$ periods; each $\bfy_t$ keeps its own state $\bfc_t$
    \State Standardize the resample again
    \State Compute the MAP estimate $\hat\Theta_b$ on the resample with $\sigma^*$ and $\sigma_{\mathrm{vol}}^*$ and the responses $\hat R_b$ of $\hat\Theta_b$
\EndFor
\State For each response, the 90\% band is centered on the estimate from the original sample and is as wide as the range from the 5th to the 95th percentile of $\hat R_1, \ldots, \hat R_B$, where the $q$-th percentile is the $(B+1)q$-th smallest value
\State \Return the bands
\end{algorithmic}
\end{algorithm}

Blocks are needed when the model misses part of the dependence of the data over time, for example when volatility clusters. In linear VARs with conditional heteroskedasticity, a residual-based moving-block bootstrap gives asymptotically valid inference on structural impulse responses, whereas the wild and the pairwise bootstraps do not \citep{bruggemann2016}. In a panel, the starting periods are drawn on the calendar, and every unit takes the same months, so that the shocks common to several units stay in the same resample \citep{goncalves2011}.

Since each resample is estimated with the values of $\sigma$ and $\sigma_{\mathrm{vol}}$ that cross-validation selected on the original data, the bands do not include the uncertainty about these two values. Repeating the cross-validation would add 52 estimations to each resample. They do include the variation that comes from the random mini-batches of the optimizer, which are drawn again in each resample.

The last line of the algorithm computes the bands. The percentiles follow the $(B+1)$ rule \citep{davison1997}, so with $B = 199$, as in the application, the 5th and the 95th percentiles are exactly the 10th and the 190th smallest estimates. We center the bands on the estimate from the original sample because, for some responses, the bootstrap estimates are on average closer to zero than that estimate, and the range between the two percentiles would then lie to one side of it. When every simulated path breaks down for a given shock in a resample, we leave that resample out of the band after impact.
\section{Proofs}\label{app:proofs}

This appendix proves \Cref{prop:likelihood} and shows that the endpoint logit is a strictly increasing bijection of the real line (\Cref{prop:monotonicity}).

\subsection{Proof of \texorpdfstring{\Cref{prop:likelihood}}{Proposition 3.1}}

Fix the state $\bfc$. By \Cref{ass:model}, each $g_i(\cdot\,;\bfc)$ is continuously differentiable with $g_i'>0$ and maps $\R$ onto $\R$, so it is a bijection of $\R$, and by the inverse function theorem its inverse $f_i(\cdot\,;\bfc)$ is continuously differentiable, with $f_i'(y;\bfc) = 1/g_i'\bigl(f_i(y;\bfc);\bfc\bigr) > 0$. The map $\bfz \mapsto \bfG(\bfz;\bfc)$ applies these bijections coordinate by coordinate, so it is a bijection of $\R^N$ with inverse $\bfG^{-1}(\cdot\,;\bfc)$ and a diagonal Jacobian. Since $\bfA$ is invertible, $\bfeta\mapsto\bfG(\bfA\bfeta;\bfc)$ is a continuously differentiable bijection of $\R^N$ with inverse $\bfy\mapsto\bfA^{-1}\bfG^{-1}(\bfy;\bfc)$, whose Jacobian, $\bfA^{-1}\diag\bigl(f_1'(y_1;\bfc),\ldots,f_N'(y_N;\bfc)\bigr)$, has absolute determinant $|\det\bfA|^{-1}\prod_{i} f_i'(y_i;\bfc)$. By \Cref{ass:model}, $\bfeta_t$ is independent of $\bfc_t$, with density $\prod_j p_j(\eta_j)$, so the change-of-variables theorem applied conditionally on $\bfc_t = \bfc$ gives \eqref{eq:cov_formula}. \qed

\subsection{Monotonicity and range of the endpoint logit}

\begin{proposition}\label{prop:monotonicity}
Let $r_\theta$ be defined as in \eqref{eq:hybrid}, with positive weights, positive output weights that sum to one, and $\phi=\tanh$. Let $f_\theta$ be the endpoint logit \eqref{eq:endpoint_logit} with $\omega>0$. Then $f_\theta'(y)>0$ for all $y\in\R$, and $f_\theta(y)\to\pm\infty$ as $y\to\pm\infty$. Hence $f_\theta$ is a strictly increasing bijection of $\R$.
\end{proposition}

\begin{proof}
We proceed in four steps.

\emph{Step 1: $r_\theta$ is increasing.} Let $\bm{h}_0=y$, $\bfa_l=\bfW_{\text{pos}}^{(l)}\bm{h}_{l-1}+\bm{b}^{(l)}$ and $\bm{h}_l=\tanh(\bfa_l)$ for $l=1,\ldots,K$, and $r_\theta(y)=\mathbf{w}_{\text{out}}'\bm{h}_K$. By the chain rule,
\[
    r_\theta'(y) = \mathbf{w}_{\text{out}}'\,\diag\!\bigl(1-\tanh^2(\bfa_K)\bigr)\,\bfW_{\text{pos}}^{(K)}\cdots\diag\!\bigl(1-\tanh^2(\bfa_1)\bigr)\,\bfW_{\text{pos}}^{(1)} .
\]
The weight matrices and the output weights have strictly positive entries, since the weights are exponentials of unconstrained parameters and the output weights are positive by construction, and the diagonal matrices have strictly positive diagonal entries, since $1-\tanh^2(a)>0$ for every finite $a$. The product is therefore positive.

\emph{Step 2: $r_\theta$ is bounded by its limits.} Let $L$ be the value of the network when every unit of the first layer equals $-1$, and $U$ its value when every unit equals $+1$. Each layer is strictly increasing in each of its inputs. Because every first-layer unit lies strictly between $-1$ and $+1$ for finite $y$, $L<r_\theta(y)<U$. Because every first-layer unit tends to $-1$ as $y\to-\infty$ and to $+1$ as $y\to+\infty$, and the network is continuous, $r_\theta(y)\to L$ and $r_\theta(y)\to U$ in these limits.

\emph{Step 3: $f_\theta$ is strictly increasing.} By \eqref{eq:endpoint_logit_derivative}, $f_\theta'(y)$ is the product of $\omega>0$, $r_\theta'(y)>0$ (Step 1), $U-L>0$, and the inverse of $(r_\theta(y)-L)(U-r_\theta(y))>0$ (Step 2).

\emph{Step 4: $f_\theta$ is onto.} As $y\to-\infty$, $\log(r_\theta(y)-L)\to-\infty$ while $\log(U-r_\theta(y))\to\log(U-L)$, so $f_\theta(y)\to-\infty$. The case $y\to+\infty$ is symmetric. A continuous, strictly increasing function that tends to $-\infty$ and $+\infty$ at the two ends of the real line is a bijection of $\R$.
\end{proof}

In words, the network stays between two limits that it approaches but never reaches, and the logit sends those limits to minus and plus infinity. The conditioner's shifts replace the constants $\bm{b}^{(l)}$, its scales multiply the weighted sums $\bfW^{(l)}_{\text{pos}}\bm{h}_{l-1}$ by positive numbers, as in \eqref{eq:affine_cond}, and the scale $\omega(\bfc)$ of the endpoint logit is positive, so the argument holds in every state.
\section{Monte Carlo Experiments: Details}\label{app:mc}

This appendix gives the parameters of the simulated economies that \Cref{sec:montecarlo} does not report, compares the responses to positive and negative shocks, and shows how the results change with the size of the networks.

\subsection{Calibration}\label{app:mc_calibration}

\Cref{subsec:mc_zlb} gives every parameter of the lower-bound economy. In the two-state economy of \Cref{subsec:mc_two_state}, the output equation \eqref{eq:ts_output} is the same in both states, with $c_x = 1.5$, $b_{xx} = 0.3$, $b_{x\pi} = -0.05$ and $\sigma_x = 1.5$. The intercepts of the inflation equation are $c_{\pi,L} = 0.7$ and $c_{\pi,H} = 9/35 \approx 0.26$. With the slopes of \Cref{subsec:mc_two_state}, they place the average of inflation at 2 if the economy stays in the low-inflation state and at 6 if it stays in the high-inflation state. The linear economy uses the coefficients of the high-inflation state, so its intercept is $\bfc_H = (1.5,\ 9/35)'$. In the two-state, linear and volatility economies, the first 500 simulated periods of each dataset are discarded.

\subsection{Positive and negative shocks}\label{app:mc_bands}

\begin{figure}[htbp]
\centering
\includegraphics[width=0.75\textwidth]{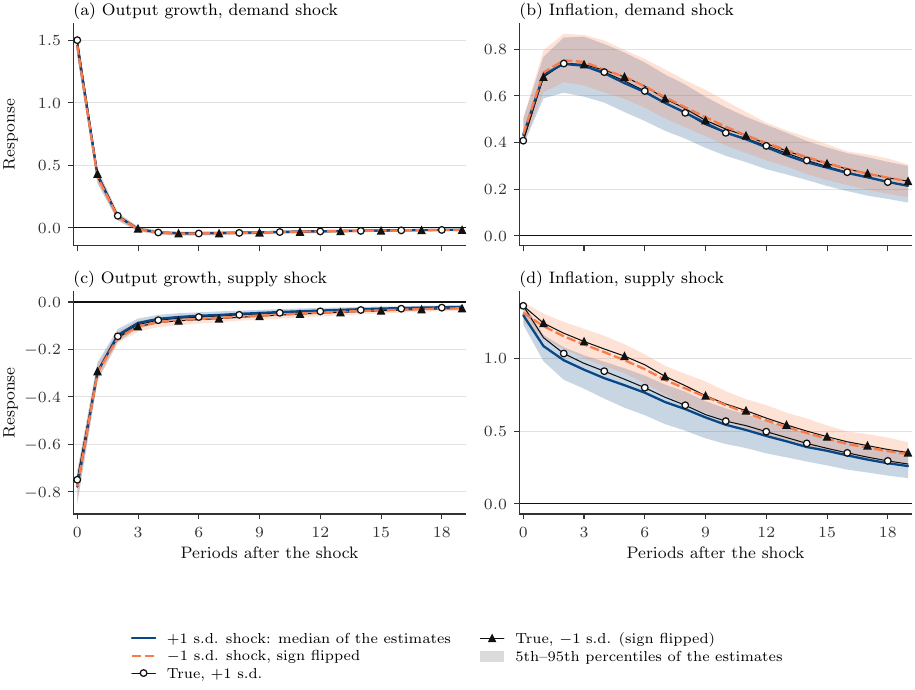}
\caption{Two-state economy: generalized impulse responses in the high-inflation state}\label{fig:mc_app_ts_high}
\vspace{0.3em}
{\footnotesize Notes: Shocks of $\pm1$ standard deviation. Solid blue line: positive shock. Dashed orange line: negative shock, with its sign flipped. Median and 5th--95th percentiles of the estimates across datasets. Black lines with markers: true responses (open circles for the positive shock, filled triangles for the negative one).}
\end{figure}

\begin{figure}[htbp]
\centering
\includegraphics[width=0.75\textwidth]{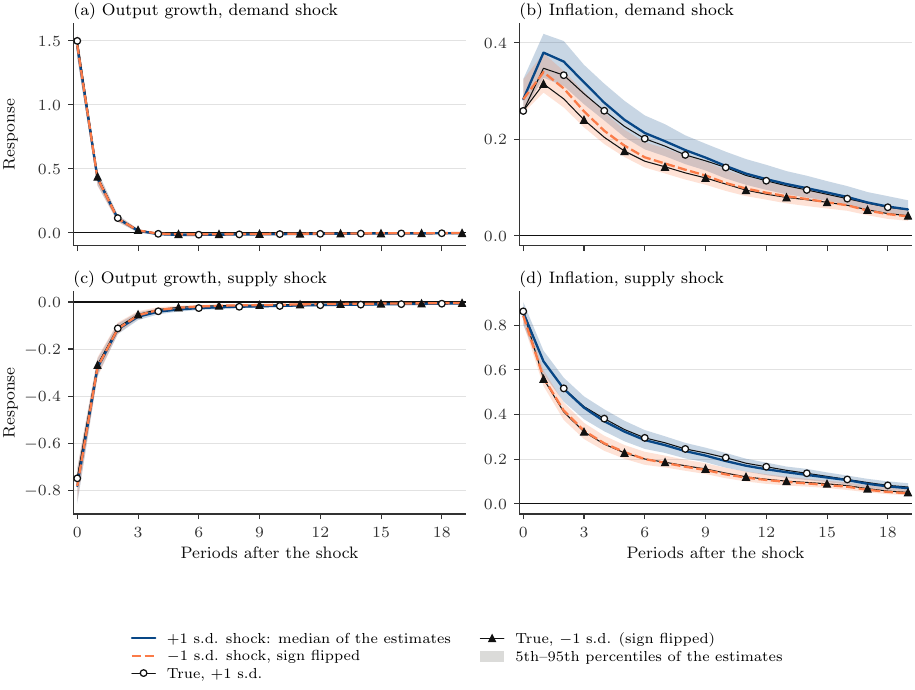}
\caption{Two-state economy: generalized impulse responses in the low-inflation state}\label{fig:mc_app_ts_low}
\vspace{0.3em}
{\footnotesize Notes: Shocks of $\pm1$ standard deviation. Solid blue line: positive shock. Dashed orange line: negative shock, with its sign flipped. Median and 5th--95th percentiles of the estimates across datasets. Black lines with markers: true responses (open circles for the positive shock, filled triangles for the negative one).}
\end{figure}

\Cref{fig:mc_app_ts_high,fig:mc_app_ts_low} complete the figures of \Cref{subsec:mc_two_state} by comparing positive and negative shocks of one standard deviation. They show the generalized responses over 20 periods in the two states of the two-state economy, with the median and the spread of the estimates across datasets. In the high-inflation state, inflation rises less after a positive supply shock than it falls after a negative one of the same size. After one period, inflation has moved by 1.08 after the positive shock and by 1.22 after the negative one in the median estimate, against 1.14 and 1.24 in the truth (\Cref{fig:mc_app_ts_high}, panel d).

\subsection{Size of the networks}\label{app:mc_size}

The estimation protocol fixes each transformation at 2 hidden layers of 16 units and the conditioner at 2 hidden layers of 8 units, which gives 1,960 parameters in the two-variable economies. We compare it with a smaller network, with 8 units per layer in the transformations and 4 in the conditioner (568 parameters), and a larger one, with 3 layers of 32 units in the transformations and 2 layers of 16 in the conditioner (11,464 parameters). For each network, we choose the conditioner prior again by four-fold cross-validation on the first dataset and estimate the model on the first 10 datasets of each economy. \Cref{tab:mc_size} reports the results. Halving the network changes the errors by less than two percentage points, in either direction, and the larger network raises them by up to about one percentage point. In the lower-bound economy, the held-out score of the larger network, 1.315, is clearly worse than those of the other two networks, 1.239 and 1.242, so the cross-validation that chooses $\sigma$ would also reject the larger network. In the other two economies, the three held-out scores differ by less than 0.004.

\begin{table}[htbp]
\centering
\small
\caption{Size of the transformations and the conditioner: first 10 datasets of each economy}\label{tab:mc_size}
\begin{tabular}{llcccc}
\toprule
 & & & & \multicolumn{2}{c}{Median error of a single estimate (\%)} \\
\cmidrule(lr){5-6}
Economy & Network & $\sigma$ & Held-out score & On impact & Periods 1--19 \\
\midrule
Lower bound & Smaller & 0.5 & 1.239 & 3.8 / 4.5 & 9.0 / 8.9 \\
 & Baseline & 0.5 & 1.242 & 4.1 / 5.2 & 9.9 / 10.2 \\
 & Larger & 4.0 & 1.315 & 5.1 / 5.5 & 11.0 / 10.9 \\
Two states & Smaller & 0.25 & 1.732 & 2.8 / 3.1 & 7.0 / 8.0 \\
 & Baseline & 0.25 & 1.735 & 2.8 / 2.8 & 6.3 / 6.9 \\
 & Larger & 0.25 & 1.732 & 2.6 / 3.3 & 6.9 / 7.8 \\
Linear & Smaller & 0.1 & 1.933 & 2.3 / 2.4 & 4.1 / 6.4 \\
 & Baseline & 0.05 & 1.932 & 2.1 / 2.2 & 4.5 / 4.6 \\
 & Larger & 0.1 & 1.934 & 2.6 / 2.6 & 4.2 / 5.7 \\
\bottomrule
\end{tabular}
\par\smallskip
{\footnotesize Notes: Held-out score: the four-fold cross-validation score on the first dataset at the chosen $\sigma$ (negative log-likelihood per observation). Errors of the generalized responses at the two points of evaluation of each economy, defined as in \Cref{subsec:mc_design}: the median, over the first 10 datasets, of the error of a single estimate. For the larger network in the lower-bound economy, the chosen $\sigma$ is the top of the grid.}
\end{table}

The volatility network of the extension has 2 hidden layers of 8 units, the size of the conditioner, which gives 114 parameters with two state variables and two shocks. We compare it with networks of 4 units (42 parameters) and 16 units (354 parameters) per layer in the economy of \Cref{subsec:mc_volatility}. For each size, we choose $\sigma_{\mathrm{vol}}$ again by cross-validation and estimate the model on all 100 datasets. The responses hardly depend on the size: the typical error on impact is between 3.5\% and 4.1\% for all three sizes, and the error over periods 1 to 19 between 8.9\% and 10.0\%. The best held-out scores differ by less than 0.001, so cross-validation cannot tell the sizes apart. The estimated variance of the supply shock relative to the demand shock at the high-inflation state has a median of 7.2, 7.1 and 6.7 for 4, 8 and 16 units, against a true value of 6.4, and for every size the spread across datasets contains the true value at every point between the low and the high state.
\clearpage
\section{Data Sources and Panel Construction}\label{app:data_sources}

\subsection{Variables and sources}

The panel has three monthly variables for nine advanced economies: Canada, France, Germany, Italy, Japan, the Netherlands, Spain, the United Kingdom and the United States. All series come from the OECD Main Economic Indicators \citep{oecdmei}, retrieved through Haver Analytics. Industrial production is the index of total industrial production excluding construction, seasonally adjusted by the OECD. Consumer prices are measured by the all-items consumer price index, which we adjust for seasonality with a robust STL decomposition with a period of 12 months. The interest rate is the OECD short-term interest rate, a three-month money-market rate, in percent, and for the five euro-area countries it is the same euro-area rate from 1999 onward. Each variable is standardized within each country to mean zero and unit variance, with means and standard deviations that leave out 2020 and 2021 so that the pandemic months do not set the units, and the responses are converted back to percentage points with each country's own standard deviations.

\begin{table}[H]
\centering
\caption{The panel: first month and number of observations by country}\label{tab:panel_sample}
\begin{tabular}{lcc}
\toprule
Country & First month & Observations \\
\midrule
Canada & 1973:01 & 636 \\
France & 1973:01 & 636 \\
Germany & 1973:01 & 636 \\
United Kingdom & 1973:01 & 636 \\
United States & 1973:01 & 623 \\
Spain & 1978:04 & 573 \\
Italy & 1980:01 & 552 \\
Netherlands & 1983:04 & 513 \\
Japan & 2003:07 & 270 \\
\midrule
Total & & 5,075 \\
\bottomrule
\end{tabular}

\vspace{0.3em}
{\footnotesize Notes: Monthly observations up to 2025:12 that enter the likelihood. The United States has 13 months fewer than the other countries that start in 1973. Its short-term rate has no value for April 2020 in the source, so the months from April 2020 to April 2021, whose state contains that value, are left out.}
\end{table}

\subsection{Sample}

The sample ends in December 2025. Each country enters when all three series and their 12 lags are available, which gives an unbalanced panel of 5,075 country-months (\Cref{tab:panel_sample}). Japan enters last, in July 2003, because its short-term rate starts in 2002. The US consumer price index was not collected in October 2025, during the federal government shutdown. For that month we use the geometric mean of the September and November index levels.
\section{Responses to Negative Shocks}\label{app:negative_shocks}

\begin{figure}[htbp]
\centering
\includegraphics[width=0.85\textwidth]{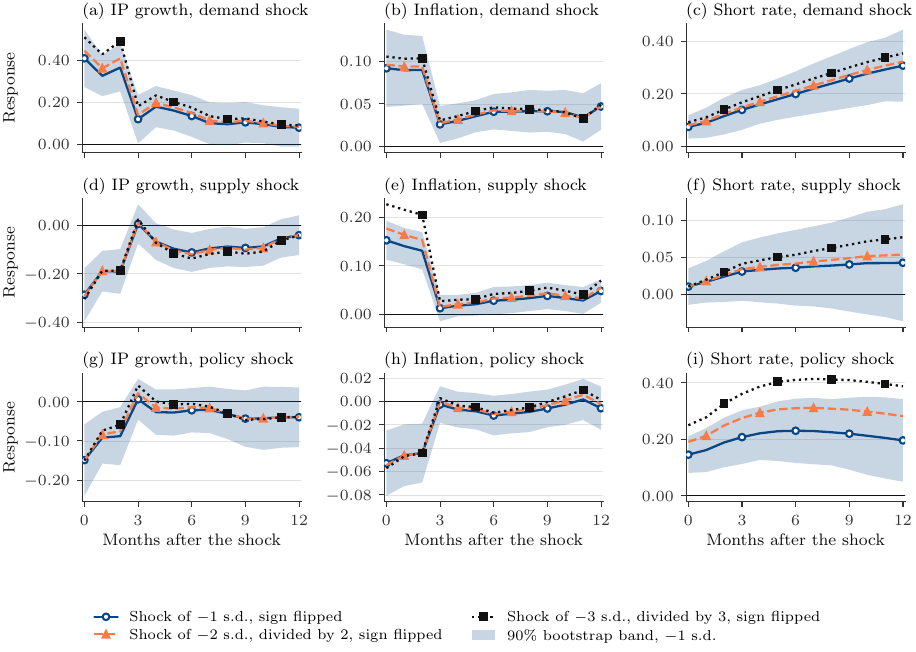}
\caption{Responses from the average state to negative shocks of different sizes}\label{fig:app_sizes_neg}
\vspace{0.3em}
{\footnotesize Notes: Responses of the United States to shocks of $-1$, $-2$ and $-3$ standard deviations, each divided by the size of its shock and with its sign flipped. Solid line with circles: $-1$. Dashed line with triangles: $-2$. Dotted line with squares: $-3$. Shaded area: 90\% band of the response to $-1$.}
\end{figure}

\Cref{fig:app_sizes_neg} shows the responses of the United States from the average state to negative shocks of one, two and three standard deviations, and \Cref{subsec:real_results} compares them with the responses to positive shocks.

\end{document}